\documentclass[sigconf]{acmart}
\AtBeginDocument{%
  }

\copyrightyear{2027}
\acmYear{2027}
\setcopyright{cc}
\setcctype{by}
\acmConference[IUI '27]{32nd International Conference on Intelligent User Interfaces}{February 08--11, 2027}{Helsinki, Finland}
\acmBooktitle{32nd International Conference on Intelligent User Interfaces (IUI '27), February 08--11, 2027, Helsinki, Finland}
\acmDOI{10.1145/3817122.3872904}
\acmISBN{979-8-4007-2765-8/2027/02}

\usepackage{framed}
\usepackage{graphicx}
\usepackage{multirow}
\usepackage{bm}
\usepackage{color, colortbl}
\usepackage{enumitem}
\usepackage{subfigure}

\newcommand{\revise}[1]{#1}
\newcommand{\glcomment}[1]{}
\newcommand{\blcomment}[1]{}
\newcommand{\interfacecallout}[1]{%
  \begingroup
  \setlength{\unitlength}{1pt}%
  \begin{picture}(0,0)
    \put(0,0){\color{white}\circle*{12}}%
    \put(0,0){\color{black}\linethickness{0.6pt}\circle{12}}%
    \put(0,0){\makebox(0,0){%
      \color{black}\normalfont\sffamily\bfseries
      \fontsize{8}{8}\selectfont #1}}%
  \end{picture}%
  \endgroup
}

\newcommand{\control}{\textbf{\texttt{No XAI}}}
\newcommand{\error}{\textbf{\texttt{Error}}}
\newcommand{\taskxai}{\textbf{\texttt{Task XAI}}}
\newcommand{\taskxaierror}{\textbf{\texttt{Task XAI + Error}}}
\newcommand{\errorxai}{\textbf{\texttt{Error XAI}}}
\newcommand{\errorxaiplus}{\textbf{\texttt{Task XAI + Error XAI}}}

\newcommand{\ignore}[1]{}

\usepackage{xspace}
\newcommand{\etal}{\emph{et al.}\xspace}
\newcommand{\paratitle}[1]{\vspace{1.0ex}\noindent\textbf{#1}}
\newcommand{\ie}{\textit{i.e.,}~}
\newcommand{\eg}{\textit{e.g.,}~}
\begin{document}

\title{Error XAI: Residual-Based Explanations for Reliable Human–AI Decision Making under Distribution Shifts}








\author{Gaole He}
\affiliation{%
  \department{Department of Computer Science}
  \institution{National University of Singapore}
  \city{Singapore}
  \country{Singapore}}
\email{hegaole@nus.edu.sg}

\author{Brian Y. Lim}
\affiliation{%
  \department{Department of Computer Science}
  \institution{National University of Singapore}
  \city{Singapore}
  \country{Singapore}
}
\email{brianlim@nus.edu.sg}
\authornote{Corresponding author}


\begin{abstract}
Explainable AI (XAI) is widely used to support human decision making, yet it can foster miscalibrated reliance, especially under distribution shifts where AI performance degrades unpredictably. 
Conventional XAI focuses on explaining predictions, which may reinforce incorrect AI advice and hinder calibrated use of AI assistance.
We argue that explanations should instead reveal when and where AI is likely to fail. 
From a human–AI decision making perspective, distribution shifts create shared uncertainty for both users and AI systems, and simply increasing trust or understanding is insufficient to maintain reliable joint performance. 
To this end, we introduce \textbf{Error XAI}, a residual-based explanation approach that surfaces systematic prediction errors associated with distribution shifts to support reliance calibration and adjustment of AI predictions.
In a between-subjects study ($N=158$), Error XAI improved overall human–AI team performance \revise{under distribution shifts} and \revise{supported more accurate estimates by providing task-specific knowledge of AI error patterns and correction guidance}.
\revise{Reliance benefits varied across configurations: error information was associated with lower over-reliance in several conditions, while jointly presenting Error XAI and explanations of AI predictions reduced under-reliance.}
Our findings suggest that exposing AI errors associated with distribution shifts can help users recognize model failures, adjust AI predictions, and calibrate reliance during deployment. \revise{Code and data are available on Github.\footnote{\url{https://github.com/RichardHGL/ErrorXAI_IUI2027}}}
\end{abstract}





\maketitle

\section{Introduction}
In recent years, the adoption of AI systems as decision support tools has accelerated across diverse domains~\cite{lai2021towards,elhaddad2024ai,soori2024ai}. 
While these systems often demonstrate strong task performance, they remain imperfect and prone to errors~\cite{ehsan2022seamful}. 
Thus, to achieve complementary team performance, decision makers need to identify when AI systems are reliable and they could adopt AI advice. 
At the same time, they also need to recognize the potential flaws of AI systems and override or correct AI advice when necessary. 
Such calibrated use of AI, often termed \textit{appropriate reliance}, remains difficult to achieve~\cite{lai2021towards,rong2023towards}. 
Empirical studies consistently show patterns of over- and under-reliance, which undermine joint decision quality~\cite{lee2004trust,schemmer2023appropriate}.
Consequently, a growing body of research~\cite{rong2023towards,liao2021human,lai2021towards} has sought to develop methods and tools that better facilitate appropriate reliance and reliable human-AI collaboration.

Explainable AI (XAI) methods~\cite{dwivedi2023explainable} 
have been widely studied to facilitate user understanding and promote appropriate reliance~\cite{rong2023towards,wang2021explanations,liao2021human,lai2021towards}. 
However, many XAI methods primarily explain or justify AI predictions and can inadvertently reinforce incorrect advice, leading to persuasive rather than diagnostic explanations~\cite{lai2021towards,wang2021explanations,Zhang-FAT-2020}. 
Uncertainty indicators~\cite{prabhudesai2023understanding,salimzadeh2024dealing,Zhang-FAT-2020,li2025confidence,bansal2021does} 
can signal possible AI errors, but they often fall short in providing actionable correction guidance for error correction. 
These limitations become especially important during deployment, where users may encounter data that differ from the training distribution.
Although retraining or fine-tuning the model is one possible response to such distribution shifts, it is often unavailable to downstream users and organizations who rely on externally maintained AI systems. Moreover, retraining large models is computationally and financially expensive, especially when shifts are frequent or localized to small regions of the input space. 
These socio-technical constraints call for lightweight, human-centered mechanisms for surfacing AI errors at decision time, helping users recognize where model predictions may fail, calibrate their reliance accordingly, and correct flawed AI predictions using actionable correction cues.

\begin{figure}[htbp]
    \centering
    \includegraphics[width=\linewidth]{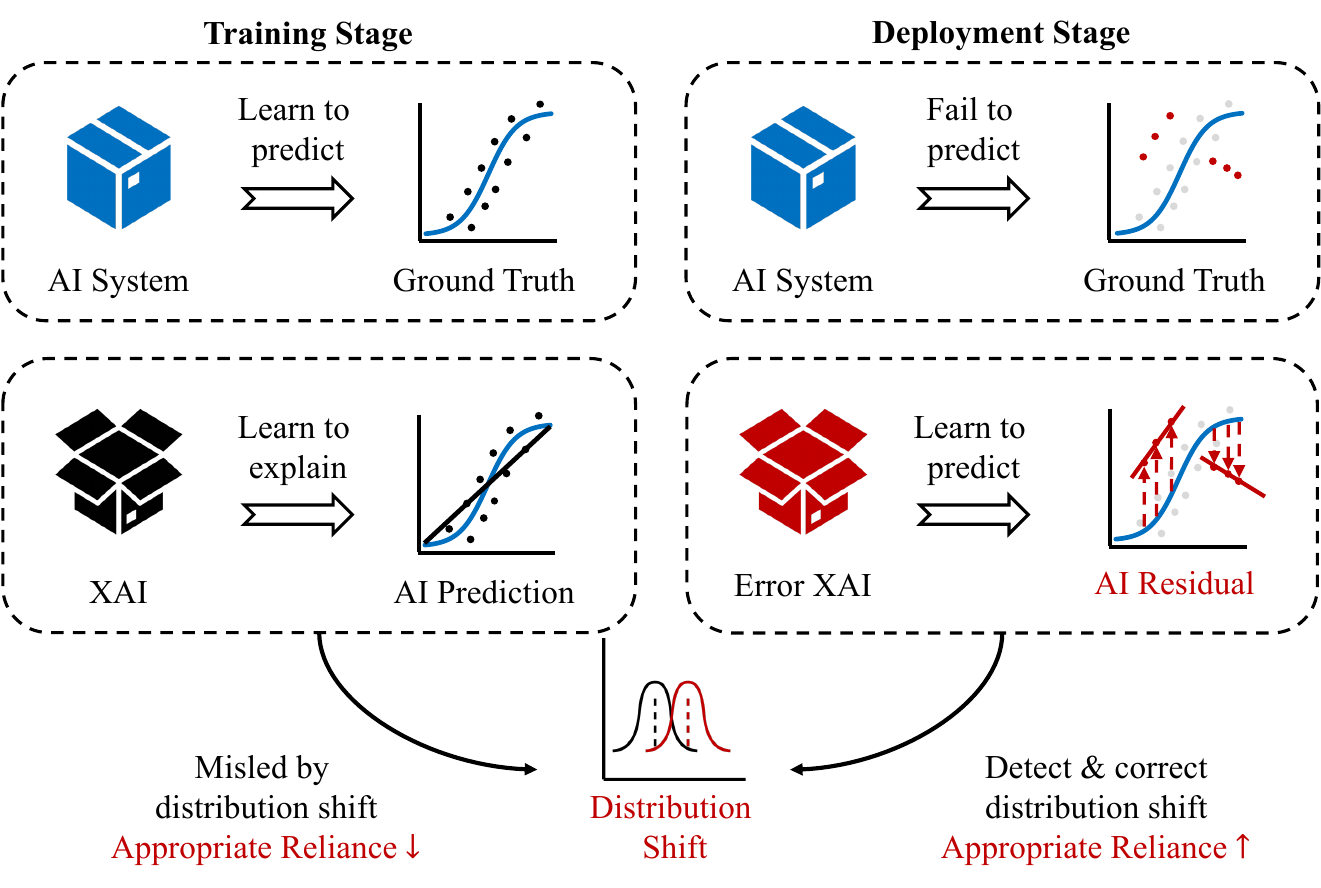}
    \caption{Conceptual illustration of Error XAI. During deployment, distribution shift may cause AI predictions to diverge from ground truth, resulting in residuals; Error XAI predicts and explains these residuals to help users recognize potential model failures and calibrate their reliance on AI.}
    \label{fig:concept}
    \Description{A two-column diagram contrasts training and deployment. During training, the AI model fits ground truth, while conventional XAI approximates the model's predictions. Under deployment shifts, some observations depart from the learned curve. Error XAI models the resulting residuals, shown as upward and downward adjustments. The bottom illustrates the proposed effects on appropriate reliance: a decrease with prediction explanations alone and an increase with error correction.}
\end{figure}


To address this research gap, we propose Error XAI, an explainable AI method that provides actionable correction guidance in the form of prediction residuals (\ie the gap between ground truth and AI prediction) associated with distribution shifts. 
As shown in Figure~\ref{fig:concept}, Error XAI predicts and explains residuals that may emerge during deployment, helping users recognize where the AI system may fail, calibrate their reliance, and take corrective actions.
In the same spirit as Seamful XAI~\cite{ehsan2022seamful}, 
exposing these residual-based seams provides interpretable cues that highlight systematic AI errors and guide users in adjusting flawed AI advice. 
By focusing on actionable error signals rather than reinforcing AI outputs, Error XAI supports 
decision making under distribution shifts and imperfect AI assistance.

In this paper, we investigate how Error XAI---by predicting and revealing AI errors associated with distribution shifts---supports more reliable human–AI decision making. 
We focus on \textit{appropriate reliance} 
as a key behavioral mechanism in human-AI decision making, capturing how users adjust their use of AI advice within decision tasks.
Beyond evaluating reliance on the AI system, we also \revise{examine how task-specific knowledge of AI error patterns and correction guidance support users in estimating ground truth}. 
To this end, we aim to address the following research questions:

\begin{itemize}
    \item \textbf{RQ1}: How does Error XAI influence users' reliance behavior and human-AI team performance?
    \item \textbf{RQ2}: How does Error XAI support users in \revise{adjusting AI advice to better estimate ground truth}?
\end{itemize}

We validated the effectiveness of the proposed Error XAI approach through an empirical user study ($N = 158$) on house price estimation. 
The results show that, under distribution shifts, Error XAI improves overall human--AI team performance. \revise{Error information was associated with lower over-reliance in several conditions, while jointly presenting explanations of AI predictions and Error XAI mitigated under-reliance.}
Furthermore, we found that participants with access to error information (\ie predicted residuals or Error XAI) \revise{formed final estimates more closely aligned with ground truth relative to the original AI predictions} than those without. 
Meanwhile, our findings reveal an important trade-off between different types of explanations: when information about AI errors dominates, participants may be conservative and suffer from under-reliance, whereas comprehensive and credible explanations can shift them toward over-reliance. 
These findings highlight the \revise{need to balance} supportive and critical information when designing explanations or interventions for human–AI decision making.

Our contributions can be summarized as:
\begin{itemize}
    \item \textbf{Design approach}: We introduce Error XAI, a residual-based explanation mechanism that \revise{uses interpretable models to predict and explain} AI errors under distribution shifts and provides actionable cues for adjusting flawed AI predictions.
    \item \textbf{Empirical insights}: We demonstrate that residual-based error explanations can mitigate miscalibrated reliance, improve performance of human–AI teams under distribution shifts, and \revise{support more accurate estimates by providing task-specific error knowledge and correction guidance}.
    \item \textbf{Design implications}: We identify trade-offs between supportive and diagnostic explanations, highlighting the need to balance AI-supportive and error-oriented signals to promote appropriate reliance and reliable human-AI collaboration in out-of-distribution settings.
    \item \textbf{Methodological tools}: We provide study designs and metrics for assessing user reliance and ground truth \revise{estimation} for regression tasks in human–AI decision making.
\end{itemize}

\section{Related Work}
This paper proposes the \textbf{Error XAI} method to explain the AI prediction residuals, which can reflect the potential errors of AI predictions and help calibrate user reliance on AI systems. 
Thus, we position our work in the following realms of related literature: human-AI collaboration and appropriate reliance ($\S$\ref{sec-rel-AR}), explainable AI ($\S$\ref{sec-rel-XAI}), and indicators of AI uncertainty and errors ($\S$\ref{sec-rel-error}).

\subsection{Human-AI Collaboration and Appropriate Reliance}
\label{sec-rel-AR}
Research in human–AI collaboration has examined how people and AI systems jointly accomplish tasks, emphasizing issues such as coordination, complementary performance, and calibrated reliance between users and AI systems~\cite{seeber2020machines,lai2021towards,zhang2021ideal,zhang2025exploring}. 
Within this line of work, appropriate reliance~\cite{schemmer2022should,schemmer2023appropriate,raees2026people,lee2004trust} has been identified as a key behavioral mechanism to achieve complementary team performance~\cite{bansal2021does,he2025conversational}. 
However, according to a series of empirical studies of human-AI decision making~\cite{lai2021towards,green2019disparate,green2019principles,Lai-CHI-2020,poursabzi2021manipulating}, a human-AI team typically outperforms the human alone but seldom outperforms the AI system~\cite{liu2021understanding}. 
Further analyses attribute this gap primarily to two forms of miscalibrated reliance: \textbf{under-reliance}, where decision makers fail to defer to superior AI advice; and \textbf{over-reliance}, where decision makers follow inferior AI advice despite being able to outperform the AI system. 
To further understand the cause of under- and over-reliance, researchers have extensively analyzed the impact of different factors related to human (\eg cognitive bias~\cite{he2023knowing,rastogi2022deciding,nourani2021anchoring}), AI system (\eg performance~\cite{Zhang-FAT-2020,Rechkemmer-CHI-2022}), and tasks (\eg task complexity~\cite{salimzadeh2023missing}). 
To promote appropriate reliance, researchers have proposed various interventions and toolkits to enhance user understanding of AI systems~\cite {cai2019hello,Lai-CHI-2020,wang2021explanations}, foster a critical mindset for adopting AI assistance~\cite {buccinca2021trust,he2024err,ma2025towards}, and calibrate user perception~\cite{Chiang-IUI-2022,he2023knowing,Lu-CHI-2021}. 
For example, educational interventions like a tutorial to increase AI literacy~\cite{Chiang-IUI-2022,cai2019hello}, calibrating user perception~\cite{he2023knowing,Lu-CHI-2021}, or acknowledging the weakness of AI systems~\cite{Lai-CHI-2020} have been found effective in promoting appropriate reliance on AI systems. 
Meanwhile, another line of research~\cite{wang2021explanations,rong2023towards,liao2021human,ehsan2021operationalizing} focuses on providing meaningful explanations of AI systems to improve user understanding and calibrate reliance.

However, appropriate reliance becomes particularly challenging when AI systems encounter out-of-distribution (OOD) data. 
Prior work has shown that distribution shifts can substantially change the dynamics of human-AI decision making. 
Liu \etal~\cite{liu2021understanding} found that although AI performance degrades on OOD data, human-AI teams may sometimes outperform AI alone, suggesting the potential value of human oversight when model reliability breaks down. 
Chiang \etal~\cite{Chiang-IUI-2022} further showed that informing users about model performance gaps across distributions can reduce over-reliance on inaccurate AI advice. 
Together, these studies show that users can benefit from knowing that AI reliability may change across data distributions, but they leave open how users should adjust specific AI predictions when such reliability changes lead to errors.
In such cases, reliance calibration alone may be insufficient: even if users become more cautious about AI advice, they may still lack actionable guidance on how the prediction should be adjusted. 
Our work addresses this gap by moving from awareness of OOD failures to residual-based correction support. Specifically, Error XAI predicts and explains AI prediction residuals under distribution shifts, providing decision-relevant cues for adjusting AI advice. 
To the best of our knowledge, this is among the first efforts to explicitly integrate user-facing distribution shift adaptation into human-AI decision workflows.

\subsection{Explainable AI}
\label{sec-rel-XAI}

Explainable AI (XAI)~\cite{nauta2023anecdotal,dwivedi2023explainable} has emerged as a vital research topic to improve the transparency, trustworthiness, and accountability of AI systems (especially machine learning models). 
Prior work has primarily focused on two complementary directions: post-hoc XAI methods (\eg feature attribution methods such as SHAP~\cite{lundberg2017unified} and LIME~\cite{ribeiro2016should}) and glassbox models that are interpretable by design (\eg decision trees~\cite{quinlan1986induction}, rule lists~\cite{lakkaraju2016interpretable,letham2015interpretable,ribeiro2018anchors}, and generalized additive models~\cite{hastie1986generalized,abdul2020cogam,caruana2015intelligible}). 
While these approaches provide valuable insights into model behavior, they often emphasize exposing internal mechanisms rather than supporting the practical needs of end-users. 
This gap motivates a shift toward more human-centered XAI~\cite{liao2021human,ehsan2020human}. 
Unlike scientists and engineers who develop a technical understanding of AI working mechanisms, broad stakeholders of AI systems may have diverse information needs~\cite{langer2021we,preece2018stakeholders}. 
Thus, there is no one-size-fits-all solution for different users~\cite{liao2021human,he2025conversational}. 
To fulfill personalized information needs, researchers summarized different desiderata~\cite{wang2021explanations}, properties~\cite{miller2019explanation,miller2023explainable,jacovi2023diagnosing}, and mapping between user needs and XAI methods~\cite{liao2020questioning}. 

Recent research highlights that explanations are only effective if they align with the cognitive needs and goals of human decision makers~\cite{miller2019explanation,chen2023understanding,wang2019designing,lim2025diagrammatization,zhang2022towards,matsuyama2023iris}. 
Empirical studies~\cite{chen2023understanding,abdul2020cogam,gajos2022people} also show that explanations may impose additional cognitive load or fail to improve decision outcomes if not carefully designed. 
This recognition has led to increasing interest in explanation methods that balance interpretability with usability, especially under the constraints of human cognition\cite{kaur2024interpretability,chen2023understanding,gregor1999explanations,kim2023help,langer2021we,lim2009and}. 
To reduce the cognitive load for consuming explanations, existing work has explored different methods like reducing the amount of information or providing selective explanations~\cite{lai2023selective,maehigashi2024adjusting} and visualization for quick grasp of information~\cite{selvaraju2017grad,abdul2020cogam}. 
A widely accepted approach in human-AI decision making is to provide sparse explanations~\cite{abdul2020cogam,bo2024incremental} that highlight a small number of influential features. 


Contrastive explanations~\cite{lipton1990contrastive} aim to show users why an AI made a particular prediction by comparing it with alternative outcomes. 
Recent work within human-centered XAI~\cite{jacovi2021contrastive,miller2021contrastive} shows that contrastive explanations can provide more effective features to distinguish the correct answer from the alternatives, which may provide more meaningful and causal explanations. Meanwhile, Bu{\c{c}}inca \etal~\cite{buccinca2025contrastive} observed that by addressing potential misconceptions with contrastive explanations between AI predictions and user choice, users get a chance to develop their task skills. 
The proposed Error XAI is contrastive in nature: it highlights the difference between AI predictions and the ground truth, using residuals to reveal potential errors and guide users in correcting AI predictions.
This provides a quantitative correction guide that both helps calibrate user reliance and supports more accurate prediction of the ground truth.

\revise{While prior work has explored how explanations and interaction designs help users assess and override AI advice~\cite{buccinca2021trust,buccinca2025contrastive,ma2025towards}, Error XAI makes systematic AI prediction errors the target of interpretable modeling. By predicting residuals under distribution shifts and explaining their feature contributions, it provides guidance on the direction and magnitude of corrections to AI predictions.}
This approach aligns with the principles of Seamful XAI~\cite{ehsan2022seamful}, which emphasizes revealing system flaws to support more informed human-AI decision making.




\subsection{Indicators of AI Uncertainty and Errors}
\label{sec-rel-error}
While AI systems have shown promising performance across multiple tasks, they are still far from perfect~\cite{ehsan2022seamful}. 
To avoid the unaffordable consequences of taking misleading AI advice in critical tasks (\eg medical diagnosis), there is an urgent need for effective indicators of AI uncertainty and errors. 
Prior work has mainly adopted numerical indicators (\eg uncertainty~\cite{prabhudesai2023understanding,salimzadeh2024dealing,cao2024designing,lim2011investigating,wang2021show} and confidence~\cite{Zhang-FAT-2020,li2025confidence,bansal2021does}) to reflect the risk of taking AI advice. 
Beyond directly presenting confidence or uncertainty estimates about AI advice, another line of work estimates AI capability using separate models.
For example, Ma \etal~\cite{ma2023should} proposed to collect user responses and model both human and AI correctness likelihood.

Besides reflecting AI uncertainty and errors at the instance level, prior work has also explored the impact of performance indicators~\cite{Rechkemmer-CHI-2022} on user trust and reliance on AI systems. 
As a representative performance metric, accuracy has been widely used to indicate the competence of an AI system at a global level. 
Prior work found that stated performance metrics (\eg stated accuracy~\cite{he2023stated,Rechkemmer-CHI-2022}) can bias users toward overestimating AI competence. However, such misperceptions may diminish once users receive feedback about the actual performance of AI systems.
Even in the absence of performance feedback, users will develop heuristics (\eg agreement with AI system in tasks where users have high self-confidence) to estimate the trustworthiness of AI systems and adjust their reliance behaviors~\cite{Lu-CHI-2021}. 

\begin{figure*}[htbp]
    \centering
    \includegraphics[width=.75\textwidth]{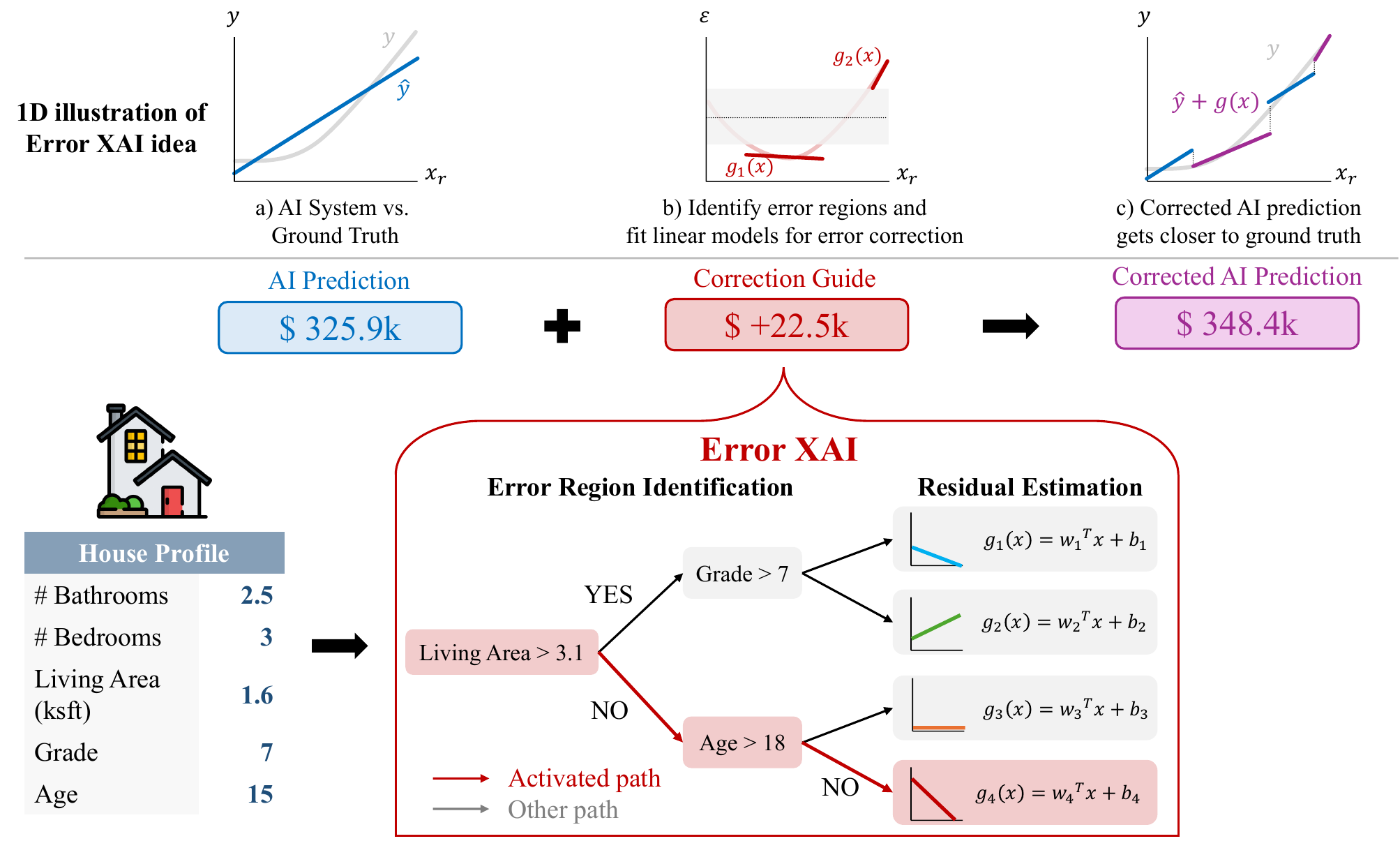}
    \caption{The upper part provides a stepwise 1D illustration of why Error XAI works.  Based on substantial error regions where the residual magnitude $|\epsilon|$ exceeds a threshold, two leaf models $g_1(x)$ and $g_2(x)$ are trained to fit the residuals. The bottom part presents an example of error correction with Error XAI. The linear model tree routes each task input to a leaf node (\ie activated leaf model), which predicts the residuals as an actionable correction guide and highlights error-prone regions (\ie the activated decision path).}
    \label{fig:overview}
    \Description{The top row contains three panels: (a) a linear AI prediction differs from a curved ground-truth function; (b) two linear models fit residuals outside a shaded band around zero; (c) adding their predicted corrections moves the AI prediction toward ground truth in those regions. Below, the house profile lists 2.5 bathrooms, 3 bedrooms, a living area of 1.6 ksft, grade 7, and age 15. The highlighted decision path selects a linear residual model. The example shows an AI prediction of 325.9k dollars and a Correction Guide of +22.5k dollars, yielding a corrected AI prediction of 348.4k dollars.}
\end{figure*}

Beyond direct indicators of AI uncertainty or errors, there has also been an active exploration of using interventions and supporting evidence to help users realize the uncertainty or errors of the AI system. 
For example, Kim \etal~\cite{kim2024m} proposed using natural language expressions of uncertainty to help calibrate user trust and reliance on AI systems. 
Meanwhile, explanations for the AI system~\cite{dwivedi2023explainable}, supporting evidence (\eg retrieved documents for a task query~\cite{he2025fine}), and similar task examples~\cite{cai2019effects} can be used to help users `debug' the AI advice, which can help calibrate user trust and reliance on AI systems.
By providing such external knowledge, users of AI systems can be more capable in distinguishing the correct AI advice from the misleading advice.

In this work, we propose Error XAI, which predicts and explains residuals in AI predictions. 
These residuals can serve as error-oriented indicators: their magnitude signals the likely size of AI prediction errors, while their direction suggests how the predictions may need to be adjusted. 
In this sense, Error XAI complements \revise{confidence scores and correctness likelihood estimates~\cite{Zhang-FAT-2020,ma2023should}} by moving beyond signaling when AI advice may be unreliable to providing interpretable guidance for how users might correct AI predictions. 
To our knowledge, few prior approaches in XAI and uncertainty communication explicitly combine error indication with interpretable correction guidance for human-AI decision making under distribution shifts.

\section{Error XAI: Correction Guide for AI Prediction Residuals}

We first describe the preliminaries of AI systems for regression tasks and global XAI with linear regression models, then articulate our Error-XAI approach. 

\subsection{Preliminary}
In many intelligent applications, AI systems are often implemented as classification or regression models. 
Classification can be formulated in a regression-like manner, with continuous outputs (\eg logits or probability scores) mapped to discrete categories.
Therefore, by focusing on regression tasks and providing mechanisms for correcting AI predictions, Error XAI captures a broad class of predictive settings and is applicable to a wide range of model families, from simple linear or tree-based models to more complex neural architectures.

\paratitle{Regression models and global linear XAI}. In a standard regression setup, the AI system will generate a prediction $\hat{y}$ based on input features $\bm{x}$, which can be represented with $\hat{y} = f(\bm{x})$. 
Currently, the most popular AI systems are based on deep neural networks, which can achieve excellent performance with modeling complex data distributions. 
However, the complex structure of AI systems makes them hard to interpret. 
Considering the relatively low cognitive load of laypeople, global XAI methods based on linear regression models have received substantial attention in both academic research and industry practice~\cite{abdul2020cogam,rong2023towards}.
In this setting, the linear model serves as an interpretable surrogate that approximates the AI system's predictions, rather than as a replacement for the underlying model. \revise{We refer to this prediction-focused explanation as \textbf{Task XAI} in our study.} 
Such global XAI models can be formally represented as:

\begin{figure*}[tp]
    \centering
    \begin{minipage}[t]{0.52\textwidth}
        \vspace{0pt}
        \centering
        \subfigure[AI-assisted decision making.\label{fig:xai-interface}]{%
            \begingroup
            \setlength{\unitlength}{\linewidth}%
            \begin{picture}(1,0.703364)
              \put(0,0){\includegraphics[width=\linewidth]{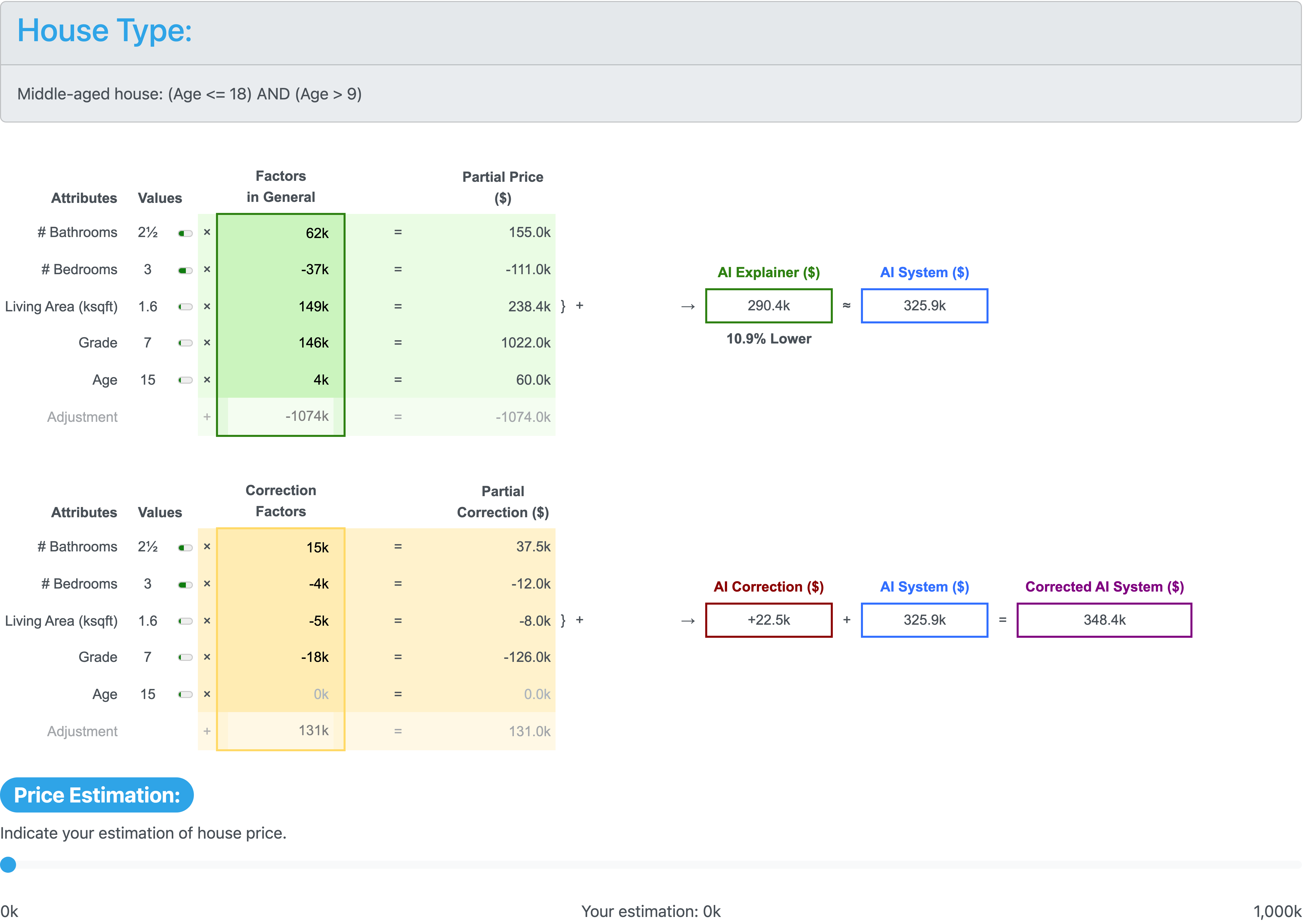}}%
              \put(0.20,0.677){\interfacecallout{1}}%
              \put(0.46,0.565){\interfacecallout{2}}%
              \put(0.46,0.322){\interfacecallout{3}}%
            \end{picture}%
            \endgroup
        }
    \end{minipage}\hfill
    \begin{minipage}[t]{0.45\textwidth}
        \vspace{0pt}
        \centering
        \subfigure[Independent decision making.\label{fig:independent-decision}]{%
            \includegraphics[width=\linewidth]{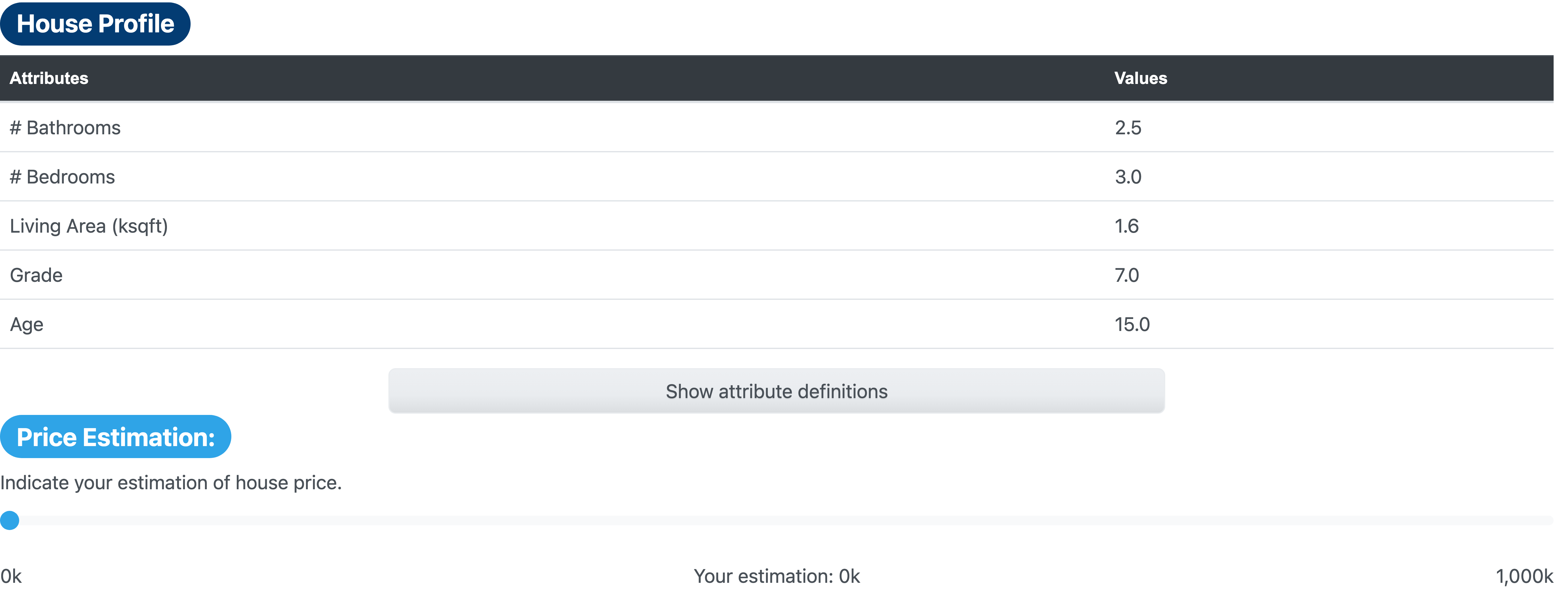}%
        }
        \par\medskip
        \subfigure[Feedback.\label{fig:decision-with-label}]{%
            \includegraphics[width=\linewidth]{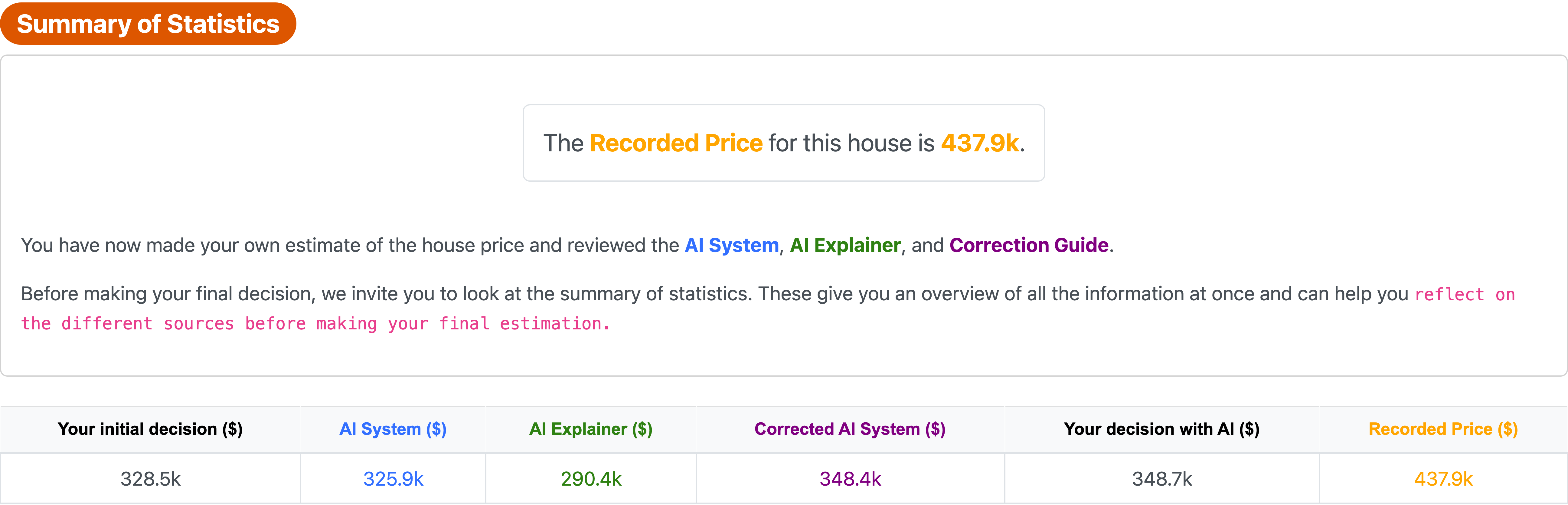}%
        }
    \end{minipage}
    \caption{Study interfaces. (a) AI-assisted estimation in the Task XAI + Error XAI condition. \revise{Numbered markers identify the (1) applicable error region, (2) Task XAI's global approximation of the AI prediction, and (3) the Correction Guide's explanation and application of the predicted residual.} (b) Independent estimation using the house profile. (c) Feedback showing the recorded price alongside the participant's initial and assisted estimates and the AI outputs.}
    \label{fig:study-interfaces}
    \Description{Three interface screenshots. The large left screenshot shows a house-type rule, the Task XAI feature contributions and prediction, the Correction Guide's residual contributions and corrected AI prediction, and the participant's estimate slider. The upper-right screenshot shows the house profile and slider for independent estimation. The lower-right screenshot is cropped to the Summary of Statistics section, retaining the recorded price and a table comparing the participant's initial and assisted estimates with the AI outputs. The repeated house profile is omitted from this feedback panel.}
\end{figure*}

\begin{equation}
\label{eq:global}
\tilde{y}_g = \sum_{i}{w_g^{(i)} x^{(i)}} + b
\end{equation}
where $x^{(i)}$ is the $i$-th feature value of the instance, $w_g^{(i)}$ is the explanation factor for that feature, $b$ as the bias term and $\tilde{y}_g$ is the estimated AI prediction. 
\revise{The Task XAI panel (marker 2) in Figure~\ref{fig:xai-interface} displays these feature contributions as \textit{Partial Price} values.} 
The global XAI is trained by fitting a linear regression model \revise{to AI predictions (\ie $\hat{y}$) rather than ground truth, using mean squared error (MSE) over the whole training dataset}.

\subsection{Error-XAI}
Our proposed method aims to learn a residual model $g$, such that $\revise{\hat{\epsilon}} =  g(\bm{x}) \approx \epsilon = y - f(\bm{x})$, where $\epsilon$ denotes the \revise{true residual}.
However, the sources of AI prediction residuals are often diverse. For instance, an AI system may produce incorrect predictions due to data distribution shifts~\cite{liu2021understanding}, or because of extreme data points that act as outliers within the training distribution. 
Meanwhile, even for residuals from the same source (\eg data distribution shifts), there may exist multiple distinct modes of residual impacts. 
To address the complexity brought by heterogeneous sources of residuals and provide interpretable correction guidance for AI predictions, two key challenges must be tackled: (1) how to identify the underlying source of prediction residuals, and (2) how to correct these residuals while maintaining model sparsity for interpretability.


Inspired by the use of model trees~\cite{landwehr2005logistic} in Incremental XAI~\cite{bo2024incremental}, we proposed to address the above challenges with a combination of glassbox models --- decision tree and sparse linear models.
First, we introduced a decision tree model to enable automatic identification of residual sources based on tree partition algorithms. 
A decision tree induces a partition of the input space 
$\mathcal{X}$ into $L$ disjoint regions 
$\{ \mathcal{R}_k \}_{k=1}^L$, one per leaf. 
For example, we identified region $\textnormal{Living Area}\le3.1, \textnormal{Age}\le18$ as a source of residual for the house price estimation task in Figure~\ref{fig:overview}. 
Each identified residual source can be represented as a leaf node of the decision tree model. 
Considering the limited cognitive load of laypeople, we choose to learn sparse linear models for each detected error region. 
The $k$-th leaf model can be represented as  $g_k(\bm{x}) = \bm{w}_k^\top\bm{x} + b_k$. 
The proposed Error-XAI model can be formally defined as:
\begin{equation}
\label{eq:full_error_xai}
g(\bm{x}) \;=\; \sum_{k=1}^L \mathbb{I}\{\bm{x} \in \mathcal{R}_k\}\, g_k(\bm{x})
\;=\; \sum_{k=1}^L \mathbb{I}\{\bm{x} \in \mathcal{R}_k\}\,(\bm{w}_k^\top \bm{x} + b_k),
\end{equation}
where $\mathbb{I}$ is a binary indicator of the event. 
To help understand how Error XAI works, we provide an illustration in Figure~\ref{fig:overview}. 
Each error region $\mathcal{R}_k$ is defined by a decision tree path that routes inputs to its leaf model $g_k(\bm{x})$.

\begin{table*}[hbpt]
	\centering
	\caption{Validation study results for Error XAI methods on wine quality estimation, house price estimation, and bike sharing datasets under realistic and synthetic distribution shifts. Larger $R^2$ scores and smaller MAE indicate better regression results.}
	\label{tab:modeling-res}%
	\begin{small}
        \scalebox{0.95}{
	\begin{tabular}{c| l | c c| c c | c c| c c}
	    \hline
        \multirow{3}{*}{Distribution Shifts} & \multirow{3}{*}{Dataset}& \multicolumn{4}{c|}{Random Forest}& \multicolumn{4}{c}{XGBoost}\\
        \cline{3-10}
        & & \multicolumn{2}{c|}{AI}& \multicolumn{2}{c|}{AI + Error XAI}& \multicolumn{2}{c|}{AI}& \multicolumn{2}{c}{AI + Error XAI}\\
     \cline{3-10}
     & &  $R^2$& MAE&  $R^2$& MAE&  $R^2$& MAE&  $R^2$& MAE\\
	    \hline \hline
        \multirow{3}{*}{Realistic}&Wine~\cite{Cortez2009ModelingProperties}& -0.552& 0.80& 0.267& 0.54& -0.71& 0.85& 0.262& 0.54\\
        & House~\cite{kingcounty}& 0.095& 248.1k& 0.795& 129.2k& 0.219& 226.5k& 0.798& 126.3k\\
        & Bike~\cite{bike_sharing_275}& -0.013& 89.46& 0.849& 29.49& 0.575& 52.16& 0.817& 33.91\\
        \hline
        \multirow{3}{*}{Synthetic}&Wine~\cite{Cortez2009ModelingProperties}& 0.393& 0.56& 0.439& 0.54& 0.414& 0.53& 0.439& 0.51\\
        & House~\cite{kingcounty}& 0.852& 82.5k& 0.866& 78.4k& 0.879& 71.3k& 0.880& 70.4k\\
        & Bike~\cite{bike_sharing_275}& 0.877& 41.69&  0.913& 34.68& 0.950& 26.64& 0.952& 25.18\\
        \hline
	\end{tabular}}
	\end{small}
\end{table*}

In many real-world datasets, features are naturally correlated or can be meaningfully grouped (\eg based on domain knowledge). 
Group lasso~\cite{yuan2006model} applies a structured penalty that encourages the model to either select or discard entire groups of related features, leading to more stable and consistent feature selection~\cite{meier2008group}. 
From an interpretability perspective, group sparsity reduces the number of feature dimensions users must consider, thereby lowering cognitive load and making explanations more comprehensible~\cite{jacob2009group,bo2024incremental}. 
Furthermore, grouping helps users focus on related features: users can reason about feature effects at the group level (\eg ``hot weather'' or ``small house'') rather than scattered effects, which better aligns with human cognitive processes in decision making. 
Thus, we apply the group lasso penalty~\cite{yuan2006model} on each leaf model. 
This reduces the number of feature groups users need to consider within each residual region.
For a linear model with parameter vector $\bm{w} \in \mathbb{R}^d$ partitioned into $G$ groups $\{w^{(1)}, w^{(2)}, \dots, w^{(G)}\}$, the group lasso penalty is defined as $\Omega(\bm{w}) = \lambda \sum_{g=1}^G \| w^{(g)} \|_2$, where $\lambda > 0$ is the regularization term. 
Each leaf model $g_k(\bm{x})$ is trained to predict the AI prediction residual $y - f(\bm{x})$ for instances assigned to region $\mathcal{R}_k$, by minimizing the squared residual-prediction error with the group lasso penalty $\Omega(\bm{w})$ applied to encourage group-level sparsity.

Instead of providing all sparse linear models to users, the Error-XAI method can provide the detected error region (\ie residual source) $\mathcal{R}_k$ and corresponding sparse linear model $g_k(\bm{x})$ to users. 
\revise{In Figure~\ref{fig:xai-interface}, \textit{House Type} (marker 1) identifies the applicable error region. The Correction Guide (marker 3) breaks down the predicted residual into feature contributions (\textit{Partial Correction}) and an intercept. Together, they yield the \textit{AI Correction}, making the basis, direction, and magnitude of the suggested adjustment to the AI prediction explicit.}


\subsection{Preliminary Validation Study}
\label{sec-study-model}

Prior to the user study, we conducted a preliminary validation to confirm that Error XAI generates informative residual estimates under distribution shifts. 
This step verifies that the explanatory signals presented to participants reflect systematic model errors rather than noise. 
Such validation is necessary to support the interpretability and behavioral relevance of the explanations used in the human–AI decision making experiment. 

We used three regression datasets from different domains: house price estimation~\cite{kingcounty} (17 features, 8 feature groups), white wine quality estimation~\cite{Cortez2009ModelingProperties} (11 features, 4 feature groups), and bike sharing~\cite{bike_sharing_275} (12 features, 4 feature groups). 
Using multiple domains helps ensure that the residual patterns captured by Error XAI are not artifacts of a particular dataset or task structure, strengthening the validity of the explanatory signals used in the subsequent study. All features are numerical, and the feature groups are manually annotated by the authors. 
To simulate realistic AI applications where out-of-distribution data can be encountered after deployment, we applied distribution shifts for the validation and test sets. 
To ensure Error XAI can learn to predict and explain AI errors in diverse distribution shifts, we considered both realistic and synthetic distribution shifts (will be detailed below). 
In all benchmarks, we adopted the $R^2$ score and mean absolute error (MAE) as evaluation metrics for regression results. To enable fair and reliable comparisons, all experimental results are averaged over ten repeated trials with different task splits.

\paratitle{Realistic Distribution Shifts}. For the wine dataset, we use white wine data as the training set and evenly split the data samples of red wine as the validation and test sets. 
For the house and bike datasets, we followed prior work~\cite{chiang2021you} and applied K-means clustering to obtain two clusters of data points with different distributions. We use one cluster as the training set and split the remaining cluster evenly into the validation and test sets. Such clustering will obtain substantial distribution shifts, for example, small houses and big houses in the house benchmark.



\paratitle{Synthetic Data Distribution Shifts}. 
For each benchmark in the synthetic setup, we followed a 3:1:1 split ratio to obtain training, validation, and test sets. 
After the split, we first learned a decision tree model for each benchmark to define decision regions. 
We then randomly selected two decision regions, covering approximately $20\%$ of the training data, for injecting synthetic residual shifts.
We assigned the two selected decision regions opposite shift directions, with one inducing underestimation and the other inducing overestimation of the target variable. 
For each selected region in the training set, we sampled residuals from a normal distribution with a scale of $10\%$ of the target variable for that benchmark. 
This process converted the selected decision regions into two synthetic error regions.
We then trained a random forest regressor to learn this region-specific residual-shift pattern and applied it to the validation and test sets. 
This procedure creates controlled,region-specific, non-linear residual shifts.


\paratitle{Implementation}. 
In our study, we adopted popular and state-of-the-art regression models---random forest regressor~\cite{breiman2001random} and XGBoost regressor~\cite{chen2016xgboost}---as the AI systems, which will be trained on the training set (no data distribution shifts). 
While the \textbf{Error XAI} is trained based on the residuals of the AI system (\ie $y - f(\bm{x})$) on the validation set (with data distribution shifts). 
All evaluation results are based on the test set (with data distribution shifts). 
The learning process of \textbf{Error XAI} will first involve learning a decision tree based on the given dataset. 
Then, we replace the leaf nodes based on the linear models with group lasso regularization. By fitting the linear models on identified error regions, we obtain a series of sparse linear models to correct AI prediction residuals. 
Our implementation is based on scikit-learn\footnote{\url{https://scikit-learn.org/}}, XGBoost\footnote{\url{https://github.com/dmlc/xgboost}} and linear-tree\footnote{\url{https://github.com/cerlymarco/linear-tree}} packages.

\paratitle{Experimental Results}. As shown in Table~\ref{tab:modeling-res}, 
Error XAI produced consistent reductions in MAE and modest improvements in $R^2$ across the three benchmarks under both realistic and synthetic distribution shifts. 
When the base AI systems already achieved high predictive accuracy (\eg  XGBoost on the synthetic house and bike datasets), gains in $R^2$ were naturally limited. Nevertheless, the observed reductions in MAE indicate that the residual predictions capture systematic components of AI errors rather than random noise. 
Importantly, our goal here is not to establish algorithmic superiority, but to verify that Error XAI can reliably model and expose prediction residuals associated with distribution shifts. These results suggest that Error XAI can reliably capture structured AI errors under distribution shift, providing stable residual signals for the subsequent user study.

\section{User Study: Error XAI in Human-AI Decision Making}
To examine how Error XAI influences human–AI decision making under distribution shift, we conducted a controlled user study on house price estimation. 
In this section, we describe the tasks, experimental design and hypotheses, evaluation protocol, and procedure.
This study was approved by the university institutional review board (IRB). 

The experimental setup follows the distribution shift scenarios introduced in our preliminary validation ($\S$\ref{sec-study-model}). 
We adopted a synthetic distribution shift in the user study rather than using realistic shifts directly. 
This choice allows us to create a moderate and controlled level of AI imperfection, avoiding situations where AI errors become overly salient and dominate participants’ decisions. 
Highly visible errors may lead participants to overemphasize corrective signals, thereby confounding our ability to examine how explanations shape reliance behavior.
The synthetic setup therefore provides a balanced experimental context for studying reliance calibration under distribution shift.

\paratitle{Decision Making Setup}. 
To evaluate user reliance on AI systems, we adopted a two-stage decision making process~\cite{lai2021towards,he2023knowing,rong2023towards}: participants first made independent estimations based on house profiles (Figure~\ref{fig:independent-decision}), and then had the opportunity to revise their decisions after consulting AI assistance (Figure~\ref{fig:xai-interface}), with the form of assistance varying by experimental condition. 
After the second stage, we revealed the recorded \revise{price---the original transaction price plus any applied synthetic shift---}(see Figure~\ref{fig:decision-with-label}) and summarized estimations from different sources (\ie participants, AI system, Task XAI, Error XAI).
This final step served as feedback, \revise{intended to help participants compare their estimates with AI and corrected AI predictions and reflect on their decisions}.

\subsection{Tasks} 
We selected the house price estimation task because it represents a realistic decision making scenario in which both laypeople and AI systems possess partial and imperfect knowledge, allowing participants to form independent judgments based on commonsense and contextual reasoning. Such a task also reflects practical deployment contexts where distribution shifts (\eg market changes across regions or time) are common after model deployment. Compared to other datasets analyzed in the preliminary validation study (cf. Table~\ref{tab:modeling-res}), the house dataset exhibits moderate AI accuracy and residual predictability, creating sufficient uncertainty for participants to meaningfully engage with both AI predictions and explanations. Moreover, this task has been adopted in prior human-centered XAI research~\cite{bo2024incremental,zhang2026comparables,chen2026editable}.


\paratitle{Implementation}. Based on house profiles (see Figure~\ref{fig:independent-decision}), the participants were asked to estimate the house price within \$ 1,000k. 
To avoid putting too much cognitive load on participants, following prior work using this dataset~\cite{bo2024incremental}, we selected five features: number of bathrooms, number of bedrooms, living area size, age of house, and grade (\ie an index for quality level of construction and design). 
We simulated a deployment scenario using the synthetic distribution shift procedure described in $\S$\ref{sec-study-model}. 
Specifically, the AI system (a random forest regressor) was trained on pre-shift training set, while Error XAI learned residual patterns from a shifted validation set. 
Study tasks were sampled from a separate shifted test set to reflect post-deployment decision contexts.
To improve interpretability, each residual source (\ie a decision region detected by the Error XAI decision tree) was paired with a natural language summary (\eg see house type in Figure~\ref{fig:xai-interface}) crafted by the authors.


\paratitle{Task Selection}. We selected 20 decision tasks from the test set, including 10 tasks with distribution shifts and 10 without. 
This setup allows us to examine how Error XAI influences user reliance on the AI system across in-distribution and out-of-distribution settings.
For tasks with distribution shifts, we selected houses whose AI predictions differed from the recorded prices (\ie the shifted ground truth prices shown as feedback) by at least $5\%$, ensuring that the shift introduced a meaningful prediction error. 
We considered a house price estimate to be \textbf{Accurate} if it fell within $5\%$ of the recorded price.
Meanwhile, to simulate realistic tasks with data distribution shifts, 
we selected tasks such that AI accuracy differed by data distribution: $40\%$ accuracy for tasks with distribution shifts and $70\%$ accuracy otherwise. 
After applying the residual correction suggested by Error XAI, the accuracy for both groups of tasks was $70\%$, reflecting the intended role of Error XAI in mitigating errors associated with distribution shifts.

\subsection{Study Design}

\subsubsection{Experimental Conditions}
Based on the learned linear model weights for input features, we adopt a global XAI approach as task-specific XAI to help users develop a more coherent understanding of AI systems. 
In our study, we provide two user-facing decision-support panels: (1) \textbf{Task XAI} (Figure~\ref{fig:xai-interface}, top), a prediction-focused global explanation panel that uses a linear approximation of the AI system to summarize feature influences on AI predictions,
and (2) \textbf{Correction Guide} (Figure~\ref{fig:xai-interface},  bottom), 
a residual-focused panel that presents error information estimated by Error XAI to support correction of AI predictions.
We chose a linear global explanation as the Task XAI for two reasons. First, the decision task involves a small number of numerical features, making linear explanations intuitive and cognitively accessible for lay participants. 
Second, prior research~\cite{bo2024incremental,wang2021explanations} has shown that simple linear explanations can effectively support user understanding and decision making in similar contexts. These studies suggest that linear approximations provide information that is compatible with more complex explanation methods (\eg SHAP~\cite{lundberg2017unified} and LIME~\cite{ribeiro2016should}) while remaining easier for users to interpret in decision making settings.
Using a simpler and more interpretable baseline also helps isolate the specific contribution of error information without introducing additional cognitive complexity.


To comprehensively analyze the impact of Error XAI on user reliance, we considered a 2 × 3 factorial design with six experimental conditions. The factor Task XAI (\ie whether global explanations are shown) has two levels: none and with Task XAI. 
The factor Error Information varies the residual-based information shown in the Correction Guide, with three levels: none, error only (predicted residuals without explanations), and Error XAI (predicted residuals with sparse linear explanations showing how the residual-based correction was derived).
All experimental conditions are summarized in Table~\ref{tab:exp-conditions}. 
The predicted residuals can serve as indicators of AI errors or uncertainty, while accompanying explanations provide interpretable guidance for how corrections are derived.  
Introducing three levels of the Error Information factor allows us to disentangle the effects of error signals alone from those of interpretable correction guidance, enabling a more rigorous evaluation of how different forms of error information shape user reliance. 


\begin{table}[h]
\centering
\caption{Experimental design: a $2 \times 3$ factorial design with factors Task XAI and Error Information.}\label{tab:exp-conditions}
\scalebox{.88}{
\begin{tabular}{lccc}
\toprule
 & \multicolumn{3}{c}{\textbf{Error Information}} \\
\cmidrule(lr){2-4}
\textbf{Task XAI} & None & Error Only & Error XAI \\
\midrule
None   & \control{} & \error{} & \errorxai{} \\
Task XAI & \taskxai{} & \taskxaierror{} & \errorxaiplus{} \\
\bottomrule
\end{tabular}}
\end{table}

\subsubsection{Hypotheses}
\label{sec:hypo}
In our study, Error XAI provides correction guidance that helps users adjust AI predictions and form more accurate estimates of the ground truth house price. 
When users recognize that the AI system is imperfect and may require further corrections, they may adopt a more critical stance toward AI assistance, reducing uncritical reliance.
Prior work has shown that task-specific XAI methods (referred to as Task XAI) can contribute to over-reliance in human–AI decision making~\cite{lai2021towards,wang2021explanations,Zhang-FAT-2020}. By explicitly surfacing potential errors, Error XAI may mitigate such over-reliance. 
At the same time, when the AI system produces accurate predictions, the predicted residuals from our Error XAI are relatively small. 
This signal may lead participants to recognize that the AI predictions are likely trustworthy, thereby increasing their reliance in these scenarios.
In this way, Error XAI can also help address under-reliance on the AI system.
Thus, we hypothesize that:
\begin{framed}
\noindent\textbf{(H1)}: Compared to participants without Error XAI, participants with access to Error XAI will rely less on the AI system.\\
\noindent\textbf{(H2)}: Adding Error XAI on top of Task XAI will help users to have more appropriate reliance on the AI system.
\begin{itemize}[nosep]
    \item \textbf{(H2a)}: Adding Error XAI on top of Task XAI will help mitigate under-reliance.
    \item \textbf{(H2b)}: Adding Error XAI on top of Task XAI will help mitigate over-reliance.
\end{itemize}
\end{framed}

By introducing Error XAI, we go beyond simply presenting or explaining AI predictions: users receive \revise{task-specific knowledge of AI error patterns and} directional guidance on how AI predictions should be adjusted. 
This \revise{knowledge and correction guidance can support} users in \revise{adjusting potentially inaccurate AI advice} and refining their judgments.
In doing so, Error XAI may help users form more accurate estimates of the ground truth house price.
Building on this rationale, we propose the following hypothesis:

\begin{framed}
\noindent\revise{\textbf{(H3)}: With correction guidance from Error XAI, participants will form estimates that are relatively closer to the ground truth than to the original AI predictions.}
\end{framed}

\subsubsection{Participants} 
In our study, we retained 158 valid participants recruited from Prolific, 
who are balanced across the six experimental conditions: \control{} (25), \error{} (27), \errorxai{} (26), \taskxai{} (26), \taskxaierror{} (27) and \errorxaiplus{} (27).
All participants were proficient English speakers above the age of 18, and had completed more than 40 tasks and maintained an approval rate above $90\%$ on the Prolific platform. 
\revise{The sample included 77 female participants (48.7\%); reported ages ranged from 19 to 50 years ($M = 34.0$, $SD = 7.9$). Among all 158 participants, 57 reported at least some familiarity with house-price estimation and 60 reported AI or related technical training.} 
We used screening questions to ensure that participants understood the house price estimation task, the Task XAI, and the correction guide. 
\revise{During comprehension screening}, we excluded 112 participants who failed to demonstrate adequate comprehension, helping ensure the validity of the study. 
\revise{Appendix~\ref{sec-appendix-screenout} details the checks and exclusions by condition; Section~\ref{sec-discussion-limitations} discusses potential screening bias and evidence supporting our interpretation of the main findings.}
In addition, we excluded participants who rushed through the study (\ie completion time below 10 minutes, substantially shorter than the expected duration of 30 minutes).
All participants received a base payment of \pounds 4 (based on \pounds 8 per hour for the estimated 30-minute completion time), which the Prolific platform considered a fair wage. 
To further encourage active engagement and accurate estimations, participants earned an additional bonus of \pounds 0.10 for each prediction that was within $5\%$ of the ground truth house price.

\subsection{Measures and Variables}

\paratitle{Performance}. Following prior work on human-AI decision making in regression tasks~\cite{bo2024incremental}, we adopted the mean absolute error (MAE) as an indicator of task performance. 
Besides that, we consider cases where the user estimation falls within a $5\%$ difference of the actual house price as \textbf{Accurate}, and as \textbf{Inaccurate} otherwise. 
This binarization allows us to compute the \textbf{accuracy} metric, defined as the proportion of \textbf{Accurate} estimates across all trials. 

\paratitle{Reliance}. We record participants' initial decisions and final decisions after receiving AI assistance as $y^{(0)}$ and $y^{(1)}$, respectively. We quantify reliance by comparing how close the final decision is to a reference prediction relative to the participant's initial decision.
After receiving AI assistance, participants will make a decision based on their initial decision (\ie $y^{(0)}$) and AI advice (\ie $\hat{y}$). 
The reliance on the AI system is computed by comparing the distance between the final decision and the reference, relative to the distance between the final decision and the initial decision:
$$\textnormal{R(-U, +AI)} = \log \frac{|y^{(0)} - y^{(1)}|}{|\hat{y}  - y^{(1)}|}.$$
Similarly, we can calculate the reliance on the corrected AI system as:
$$\textnormal{R(-U, +AI*)} = \log \frac{|y^{(0)} - y^{(1)}|}{|(\hat{y} + \revise{\hat{\epsilon}}) - y^{(1)}|},$$
where $\revise{\hat{\epsilon}} = g(\bm{x})$ denotes the residual predicted by Error XAI.
Our proposed reliance metric differs from the widely adopted weight of advice. 
While the weight of advice uses the initial decision as an anchor to quantify the influence of advice on the final decision, our metric uses the final decision as an anchor, explicitly comparing the impact of AI advice relative to the initial decision. 
This formulation emphasizes the contributions of both the initial decision ($y^{(0)}$) and AI advice ($\hat{y}$) on the final decision ($y^{(1)}$). 
Because the ratio of the two distances is asymmetric, we apply a log transformation to balance reciprocal values (\eg $\log(\frac{1}{2}) = - \log(\frac{2}{1})$).
To ensure bounded values, we clip the resulting metric within [-1, 1]. \revise{Zero numerators and denominators were assigned $-1$ and $+1$, respectively; no $0/0$ cases occurred.}
A larger value for $\textnormal{R(-U, +AI)}$ indicates a higher degree of reliance on the AI system, whereas a smaller value indicates that participants relied more on their own initial judgment.

\paratitle{Appropriate Reliance}. Following prior literature on appropriate reliance on the AI systems~\cite{schemmer2022should}, we adopted relative positive AI reliance (RAIR) and relative positive self-reliance (RSR) as indicators of appropriate reliance on the AI system. 
A higher RAIR indicates reduced under-reliance on the AI system, whereas a higher RSR indicates reduced over-reliance on the AI system. \revise{The reliance patterns and calculation details are provided in Appendix~\ref{sec-appendix-additional}.}

Similar to the calculation of \textnormal{R(-U, +AI)}, to \revise{assess whether users' final estimates are closer to ground truth than to the original AI predictions}, we calculated:
$$\textnormal{R(-AI, +G)} = \log \frac{|y^{(1)} - \hat{y}|}{|y^{(1)}  - y^{(G)}|},$$
where $y^{(G)}$ is the ground truth for the task. \revise{Positive $\textnormal{R(-AI, +G)}$ values indicate final estimates closer to ground truth than to original AI predictions; negative values indicate the reverse.}

\paratitle{Covariates and other variables}. Following prior work~\cite{bo2024incremental} on the XAI analysis with the house price estimation task, we also collected user experience with the house price estimation task, user experience with the AI system, and user interest in the AI system as covariates. Besides that, we also collected user perceived helpfulness of the AI system, Task XAI, and the Correction Guide (\ie Error XAI) with a 7-point Likert scale (\textit{Do you agree or disagree that the [AI System/AI Explainer/Correction Guide] was helpful?}) and the reasons for such perception.

\subsection{Procedure}


An overview of the study procedure is provided in Figure~\ref{fig:procedure} (Appendix~\ref{sec-appendix-additional}).
Each participant took part in one experimental condition.
After providing informed consent, participants completed a brief questionnaire about their task experience, familiarity with AI, and interest in AI technologies.
They were then onboarded through step-by-step tutorials introducing the house price estimation task and the available decision aids (\ie the AI prediction, Task XAI explanations, the correction guide, and the recorded price). See Figure~\ref{fig:task-tutorial}-\ref{fig:screening-correction} in the Appendix for more details. 
Depending on their assigned condition, participants received additional tutorials explaining the Task XAI and the correction guide interfaces.
To control the data quality, we also introduce screen-out questionnaires based on the tutorials (see Figure~\ref{fig:screening-task}, \ref{fig:screening-explainer}, and \ref{fig:screening-correction} in the Appendix). Only participants who correctly answered all screen-out questionnaires can continue working on the main tasks.
Participants then completed 20 house price estimation tasks across three stages: (1) an initial independent estimate, (2) decision making with AI assistance, and (3) reveal recorded price (feedback stage). 
Finally, we collected data on perceived helpfulness regarding the AI system, the Task XAI, and the correction guide (\ie Error XAI) using both a Likert-based questionnaire and open-text feedback to clarify the reasons behind the perceived helpfulness. 

\section{Experiment}

\revise{We first report the hypothesis tests, followed by participants' perceived helpfulness ratings and qualitative feedback. Additional study details and analyses are provided in Appendix~\ref{sec-appendix-additional}.}

\subsection{Hypothesis Verification}
\begin{figure}[htbp]
    \centering
    \includegraphics[width=\linewidth]{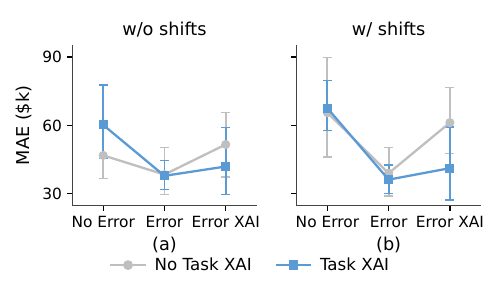}
    \caption{House price estimation performance based on mean absolute error (MAE): (a) tasks without distribution shifts and (b) tasks with distribution shifts. Error bars represent the 95$\%$ confidence interval. Under distribution shifts, we observed that participants with error information tend to achieve lower MAE (\ie better estimation).}
    \label{fig:mae-pointplot}
    \Description{Two point-and-line plots show mean MAE in thousands of dollars across No Error, Error, and Error XAI. Gray circles denote No Task XAI; blue squares denote Task XAI. Without shifts, the Error condition has the lowest mean MAE for both series. With shifts, both series fall from No Error to Error, then rise at Error XAI; the rise is larger without Task XAI.}
\end{figure}

As the dependent variables in our study were not normally distributed, we used the Aligned Rank Transform (ART) to conduct factorial nonparametric analyses. For pairwise comparisons between conditions, we performed post-hoc Mann–Whitney tests. 
To correct for error inflation as a result of testing multiple hypotheses, we applied a Bonferroni correction so that the significance threshold decreased to $\frac{0.05}{4}=0.0125$ (\textbf{H1}, \textbf{H2a}, \textbf{H2b}, \textbf{H3}). The ART analysis results for all performance metrics and reliance-based variables are presented in Table~\ref{tab:art-res}. Overall, we found more significant impacts of error Information on tasks with distribution shifts. 
\revise{Figure~\ref{fig:mae-pointplot} shows MAE across conditions using a point-and-line plot with error bars.}
Participants in the \error{}, \taskxaierror{}, and \errorxaiplus{} conditions exhibited lower MAE on average, indicating more accurate house price estimates.

\begin{table}[t]
\centering
\small
\setlength{\tabcolsep}{4pt}
\caption{Statistical analysis based on Aligned Rank Transform (ART) for the dependent variables. Interaction Effect refers to Task XAI $\times$ Error Information. AI* denotes corrected AI advice. $F$ and $p$ denote the ANOVA test statistic and corresponding $p$-value, respectively; $\eta_p^2$ denotes partial eta-squared (.06--.13: medium; $\geq .14$: large). Significant results ($p < 0.0125$) are shown in black, otherwise in grey.}
\label{tab:art-res}
\begin{tabular}{ll rrr rrr}
\hline
\multirow{2}{*}{Metrics} & \multirow{2}{*}{Factor}& \multicolumn{3}{c}{w/o shift}& \multicolumn{3}{c}{w/ Shift}\\
\cline{3-8}
& & F     & $p$& $\eta^2_p$& F     & $p$&$\eta^2_p$\\ 
\hline

\multirow{3}{*}{\begin{tabular}[c]{@{}l@{}}Accuracy\end{tabular}} 
& Task XAI & {\color{lightgray}1.8}  & {\color{lightgray}.1856} & {\color{lightgray}-}&{\color{lightgray}0.0}& {\color{lightgray}.9954}& {\color{lightgray}-}\\
& Error Information  & 5.8   & .0036 & .07& 23.1& \textless{}.0001 &.23\\
& Interaction Effect  & {\color{lightgray}4.1} & {\color{lightgray}.0185} & {\color{lightgray}-} & 8.5& .0003&.10\\
\arrayrulecolor{lightgray} \hline

\multirow{3}{*}{\begin{tabular}[c]{@{}l@{}}MAE\end{tabular}} 
& Task XAI & {\color{lightgray}0.0}  & {\color{lightgray}.8794} & {\color{lightgray}-} & {\color{lightgray}0.3}& {\color{lightgray}.5792}& {\color{lightgray}-}\\
& Error Information  & {\color{lightgray}3.1}   & {\color{lightgray}.0476} & {\color{lightgray}-} & 13.6& \textless{}.0001 &.15\\
& Interaction Effect  & {\color{lightgray}2.0} & {\color{lightgray}.1407} & {\color{lightgray}-} & 6.4& .0022& .08\\
\arrayrulecolor{lightgray} \hline

\multirow{3}{*}{\begin{tabular}[c]{@{}l@{}}${\textnormal{R(-U,+AI)}}$\end{tabular}} 
& Task XAI & {\color{lightgray}0.8}  & {\color{lightgray}.3591} & {\color{lightgray}-}& {\color{lightgray}1.0}& {\color{lightgray}.3298} & {\color{lightgray}-}\\
& Error Information  & {\color{lightgray}1.4}   & {\color{lightgray}.2383}& {\color{lightgray}-} & {\color{lightgray}0.8}& {\color{lightgray}.4387} & {\color{lightgray}-}\\
& Interaction Effect  & {\color{lightgray}3.6} & {\color{lightgray}.0301} & {\color{lightgray}-}& 5.5& .0049 & .07\\
\arrayrulecolor{lightgray} \hline

\multirow{3}{*}{\begin{tabular}[c]{@{}l@{}}${\textnormal{R(-U,+AI*)}}$\end{tabular}} 
& Task XAI & {\color{lightgray}0.5}  & {\color{lightgray}.4758}& {\color{lightgray}-} & {\color{lightgray}0.8}& {\color{lightgray}.3762} & {\color{lightgray}-}\\
& Error Information  & 4.7   & .0107 & .06& 5.8& .0037 &.07\\
& Interaction Effect  & 4.8 & .0095 & .06& 5.6& .0046 & .07\\
\arrayrulecolor{lightgray} \hline

\multirow{3}{*}{\begin{tabular}[c]{@{}l@{}}${\textnormal{R(-AI,+G)}}$\end{tabular}} 
& Task XAI & {\color{lightgray}0.1}  & {\color{lightgray}.7079} &{\color{lightgray}-} & {\color{lightgray}4.9}& {\color{lightgray}.0283} & {\color{lightgray}-}\\
& Error Information  & {\color{lightgray}0.9}   & {\color{lightgray}.4195} & {\color{lightgray}-} & 37.5& \textless{}.0001& .33\\
& Interaction Effect  & {\color{lightgray}3.7} & {\color{lightgray}.0279} & {\color{lightgray}-} & {\color{lightgray}1.3}& {\color{lightgray}.2768} & {\color{lightgray}-}\\
\arrayrulecolor{lightgray} \hline

\multirow{3}{*}{\begin{tabular}[c]{@{}l@{}}RAIR\end{tabular}} 
& Task XAI & {\color{lightgray}0.0}  & {\color{lightgray}.9975} & {\color{lightgray}-} & {\color{lightgray}0.1}& {\color{lightgray}.8112} & {\color{lightgray}-}\\
& Error Information  & {\color{lightgray}0.9}   & {\color{lightgray}.4015} & {\color{lightgray}-}& {\color{lightgray}2.0}& {\color{lightgray}.1332} &{\color{lightgray}-} \\
& Interaction Effect  & {\color{lightgray}1.9} & {\color{lightgray}.1480} &{\color{lightgray}-} & 5.5& .0051 &.07\\
\arrayrulecolor{lightgray} \hline

\multirow{3}{*}{\begin{tabular}[c]{@{}l@{}}RSR\end{tabular}} 
& Task XAI & {\color{lightgray}2.6}  & {\color{lightgray}.1094} &{\color{lightgray}-} & {\color{lightgray}1.8}& {\color{lightgray}.1834} & {\color{lightgray}-}\\
& Error Information  & {\color{lightgray}2.8}   & {\color{lightgray}.0621}& {\color{lightgray}-} & 7.9& .0005&.09\\
& Interaction Effect  & {\color{lightgray}0.4} & {\color{lightgray}.6841} &{\color{lightgray}-} & {\color{lightgray}1.9}& {\color{lightgray}.1469} & {\color{lightgray}-}\\
\arrayrulecolor{black} \hline

\end{tabular}
\end{table}

\begin{figure*}[htbp]
    \centering
    \includegraphics[width=.85\textwidth]{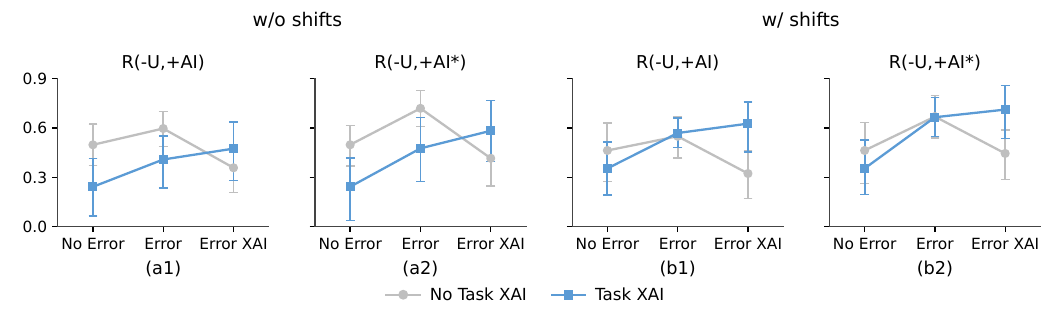}
    \caption{User reliance on AI system (a1 and b1) and corrected AI system (a2 and b2). Error bars represent the 95$\%$ confidence interval. Subplots (a1) and (a2) show the measures based on tasks without distribution shifts. Subplots (b1) and (b2) show the measures based on tasks with distribution shifts.}
    \label{fig:h1-pointplot}
    \Description{User reliance on AI system (i.e., R(-U,+AI)) and corrected AI system (i.e., R(-U,+AI*)). Error bars represent the 95$\%$ confidence interval. Subplots (a1) and (a2) show the measures based on tasks without distribution shifts. Subplots (b1) and (b2) show the measures based on tasks with distribution shifts. For tasks without distribution shift, we found that participants tend to reduce their reliance on the (corrected) AI system when Task XAI is presented (with no error information or only residuals), while increasing their reliance on the (corrected) AI system only when both Task XAI and Error XAI are presented. By comparison, in tasks with distribution shifts, participants tend to increase their reliance on the (corrected) AI system after getting error information. The only exception is the condition with only Error XAI.}
\end{figure*}

\subsubsection{The Impact of Error XAI on user reliance on AI System (\textbf{H1})} 
For tasks without distribution shifts, we did not observe a significant main effect of Error information (Table~\ref{tab:art-res}). 
However, for tasks with distribution shifts, we found a significant interaction effect between Task XAI and Error information on reliance ($R(-U,+AI)$) (Figure~\ref{fig:h1-pointplot}; ART: $F(2,152)=5.5$, $p=.0049$, $\eta^2_p=.07$, medium effect).
Post-hoc Mann–Whitney tests further clarified this interaction effect. Participants in the \errorxaiplus{} condition exhibited higher reliance on AI advice than those receiving Task XAI only (\taskxai{}, $p=.0045$) and those receiving Error XAI only (\errorxai{}, $p=.0005$). These results suggest that combining task-level explanations with residual-based error guidance can increase users’ willingness to rely on AI advice under distribution shifts. In contrast, providing error information alone tended to produce lower reliance, indicating a more cautious adoption of AI assistance. After correcting for multiple comparisons, differences involving the \taskxaierror{} condition were not statistically significant.

We further examined user reliance on the AI system after correction, based on $R(-U,+AI^*)$. Here, we still use user reliance on AI systems for conditions \control{} and \taskxai{} for comparison. As shown in Figure~\ref{fig:h1-pointplot}(b2), conditions that provided correction signals exhibited substantially higher reliance on the corrected AI predictions than those without error information. Post-hoc comparisons revealed that participants in the \errorxaiplus{} condition relied more on the corrected AI advice than those in the baseline condition (\control{}, $p=.0087$), the Task XAI only condition (\taskxai{}, $p=.0002$), and the Error XAI only condition (\errorxai{}, $p=.0016$). Similarly, participants who received correction guidance (\error{} and \taskxaierror{}) relied more on corrected AI advice than those receiving Task XAI alone ($p<.01$).
These results indicate that the residual-based correction guide plays a key role in users’ adoption of corrected AI advice.
The only exception is condition \errorxai{} (Error XAI only), which does not show a higher reliance on AI advice.
Overall, these results do not support the expectation that Error XAI reduces reliance on AI systems. Thus, \textbf{H1} is not supported.

\subsubsection{The Impact of Error XAI on appropriate reliance on AI System (\textbf{H2})} 
\begin{figure}[htbp]
    \centering
    \includegraphics[width=\linewidth]{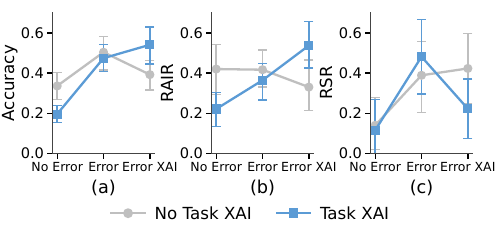}
    \caption{Task accuracy and appropriate reliance on AI systems based on tasks with distribution shifts. Error bars represent the 95$\%$ confidence interval. There are three subplots: (a) accuracy, (b) RAIR, and (c) RSR.}
    \label{fig:h2-pointplot}
    \Description{Task accuracy and appropriate reliance on AI systems based on tasks with distribution shifts. Error bars represent the 95$\%$ confidence interval. There are three subplots: (a) accuracy, (b) RAIR, and (c) RSR. We found that: (1) error information had a significant main effect on accuracy, with higher mean accuracy in conditions providing it; (2) participants in the Error and Task XAI + Error XAI conditions achieved significantly higher RAIR (reduced under-reliance) than those in Task XAI; and (3) participants in the Error, Task XAI + Error, and Error XAI conditions had higher mean RSR (reduced over-reliance) than those in No XAI and Task XAI, while the increase for Task XAI + Error XAI was not statistically significant.}
\end{figure}

Overall, participants in the conditions that provided error information (\error{} and \errorxaiplus{}) achieved the highest accuracy across all conditions (see Figure~\ref{fig:h2-pointplot}(a)). On tasks without distribution shifts, we did not observe a significant main effect of error information (Table~\ref{tab:art-res}) on appropriate reliance. 
Under distribution shifts, however, we observed a significant interaction between Task XAI and Error XAI on RAIR (ART: $F(2,152)=5.5$, $p=.0051$, $\eta^2_p=.07$) and a significant main effect of error information on RSR (ART: $F(2,152)=7.9$, $p=.0005$, $\eta^2_p=.09$), both indicating medium effect sizes.
As shown in Figure~\ref{fig:h2-pointplot}(b), participants in the \error{} and \errorxaiplus{} conditions achieved significantly higher RAIR than those in the \taskxai{} condition. Providing error information substantially improved appropriate reliance, while combining Task XAI with Error XAI produced the highest RAIR, suggesting that explanatory and corrective information jointly support calibrated reliance. 
These results indicate that Error XAI mitigates under-reliance under distribution shifts, thereby supporting \textbf{H2a}.

Meanwhile, participants with error information generally achieved significantly higher RSR than condition \control{} and \taskxai{} (see Figure~\ref{fig:h2-pointplot}(c)), indicating reduced over-reliance on the AI system. This effect was observed for both the \error{} and \taskxaierror{} conditions, suggesting that surfacing potential AI errors encourages users to rely more on their own judgment when AI predictions are likely incorrect.
The \errorxaiplus{} condition showed only a non-significant increase in RSR. Combined with the finding of increased user reliance on corrected AI advice (see Figure~\ref{fig:h1-pointplot}(b2)), this pattern suggests that while error signals promote caution, combining explanatory and corrective guidance may shift users’ reliance toward the corrected AI advice rather than their own judgment. We revisit this trade-off in Section~\ref{sec-discussion-findings}.
Therefore, \textbf{H2b} (\ie `Adding Error XAI over Task XAI will help mitigate over-reliance') is not supported. 
Overall, participants with access to error information and Error XAI demonstrated more calibrated reliance on AI systems and higher task accuracy. 
Thus, \textbf{H2} is partially supported by our experimental results. 

\subsubsection{The Impact of Error XAI on Predicting Ground Truth (\textbf{H3})} 
\begin{figure}[htbp]
    \centering
    \includegraphics[width=\linewidth]{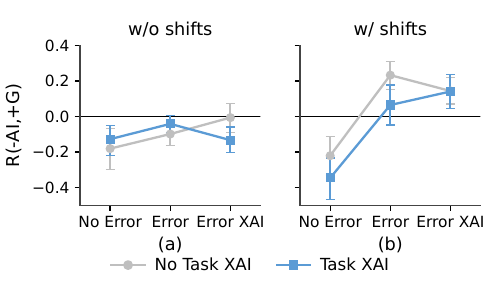}
    \caption{
    \revise{Final estimates relative to ground truth and original AI predictions} (\ie R(-AI,+G)) on (a) tasks without distribution shifts and (b) tasks with distribution shifts. Error bars represent the 95$\%$ confidence interval.}
    \label{fig:h3-pointplot}
    \Description{Final estimates relative to ground truth and original AI predictions, measured by R(-AI,+G), on (a) tasks without distribution shifts and (b) tasks with distribution shifts. Error bars represent 95 percent confidence intervals. Without distribution shifts, mean values are negative across conditions. Under distribution shifts, conditions providing error information have positive mean values, while conditions without error information have negative mean values.}
\end{figure}

On tasks without distribution shifts, we did not observe a significant main effect of error information (Table~\ref{tab:art-res}) on predicting ground truth (based on metric R(-AI,+G)). 
Meanwhile, we observed that the average R(-AI,+G) for tasks without distribution shifts is negative across conditions, indicating that the participants' final estimates were closer to AI advice than the ground truth. 
Under distribution shifts, however, we observed a significant effect of error information (ART: $F(2,152)=37.5$, $p<.0001$, $\eta^2_p=.33$), indicating a large behavioral effect. 
As Figure~\ref{fig:h3-pointplot} shows, conditions without error information (\control{} and \taskxai{}) yielded negative $R(-AI,+G)$ values, suggesting reliance on AI advice. In contrast, all conditions that provided error information exhibited positive values, indicating that participants’ final estimates shifted closer to the ground truth.
These results suggest that the correction guidance helps users \revise{refine their estimates of ground truth using task-specific error information}.
Thus, \textbf{H3} is supported by our experimental results.

\subsection{\revise{Analysis of Participant Feedback}}

\begin{figure}[htbp]
    \centering
    \includegraphics[width=\linewidth]{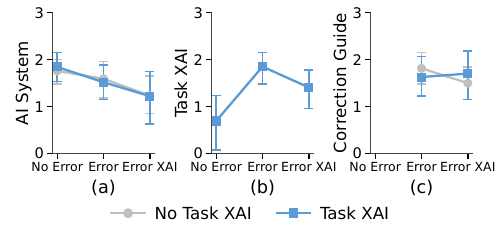}
    \caption{Participants' perceived helpfulness across conditions for (a) AI system, (b) Task XAI, and (c) Correction Guide. Error bars represent the 95$\%$ confidence interval.}
    \label{fig:helpfulness}
    \Description{Participants' perceived helpfulness across conditions for (a) AI system, (b) Task XAI, and (c) Correction Guide. Error bars represent the 95$\%$ confidence interval. We found that: (1) participants with access to error information tend to perceive the AI system as less helpful. Meanwhile, compared to providing only AI residuals, providing Error XAI shows a greater decrease in the perceived helpfulness. (2) Participants in the Task XAI + Error condition rated Task XAI as significantly more helpful than those in the Task XAI condition; the corresponding comparison between Task XAI + Error XAI and Task XAI was not statistically significant.}
\end{figure}

\paratitle{Perceived Helpfulness Analysis}. In our study, we collected the perceived helpfulness of the AI system, Task XAI, and the correction guide (\ie error information). 
To examine how the XAI interface shaped these perceptions, we visualized the results in Figure~\ref{fig:helpfulness}. 
Participants in \control{} and \taskxai{} conditions rated the AI system as more helpful than those in conditions providing predicted errors or Error XAI, although these differences were not statistically significant.
By contrast, participants in the \taskxaierror{} condition rated Task XAI as significantly more helpful than those in the \taskxai{} condition ($p=.0018$), while the difference for \errorxaiplus{} was not significant ($p=.077$). 
As for the perceived helpfulness of the correction guide, there are no significant differences across conditions.
Together, these results suggest that presenting error information may reduce perceived helpfulness of the AI system, while pairing Task XAI with error information can increase the perceived usefulness of task-specific explanations.

In addition to the Likert-based questionnaire, we also collected reasons for the perceived helpfulness. 
Overall, 87.3\% of participants reported that the AI system was helpful; 78.8\% and 86.0\% reported that Task XAI and the correction guide were helpful, respectively.
Participants’ reasons were largely consistent with the design goals of each component. Many participants valued the AI system for providing a useful baseline and improving estimation accuracy. Task XAI was appreciated for breaking down house prices into interpretable components, which improved understanding of feature contributions. Participants in conditions with error information frequently described the correction guide as helpful, as it provided actionable adjustments to refine their estimates. 
\revise{Participants' feedback themes and their frequencies are summarized in Table~\ref{tab:helpful-reasons} (Appendix~\ref{sec-appendix-additional}).} 
Participants also valued the interpretability of the correction guidance. One participant wrote `\textit{The Correction Guide allowed me to adjust the AI’s output based on specific factors like age or grade, which improved accuracy. It made the AI more transparent and actionable, helping me make better informed decisions.}' 
Such qualitative feedback illustrates how Error XAI supported informed decision making.





\section{Discussion}
\label{sec-discussion}
\subsection{Key Findings}
\label{sec-discussion-findings}
Our validation analysis shows that Error XAI can model AI prediction residuals arising from distribution shifts (cf. Table~\ref{tab:modeling-res}). 
The user study further demonstrates that Error XAI improves human–AI decision making under distribution shifts by supporting more appropriate reliance on AI assistance.
Overall, Error XAI mitigated under-reliance and showed evidence of reducing over-reliance in several conditions (cf. Figure~\ref{fig:h2-pointplot}), indicating improved reliance calibration (\textbf{H2} partially supported). 
In contrast to our hypothesis \textbf{H1}, exposing users to AI error information did not simply reduce reliance on the AI system.
Instead, participants with access to AI error information (\eg conditions \error{}, \taskxaierror{}, and \errorxaiplus{}) sometimes relied more on AI advice, suggesting that error-aware support reshapes users' reliance behavior rather than uniformly decreasing reliance. 
We also found that combining Task XAI with error information improved task performance and reliance calibration, suggesting that explanatory and corrective signals can complement each other in supporting human decision making.
Furthermore, participants who received error information were more likely to produce estimates closer to the ground truth rather than simply follow AI advice (cf. Figure~\ref{fig:h3-pointplot}), supporting \textbf{H3}.

While participants in the \errorxaiplus{} condition achieved the highest accuracy and RAIR (\ie reduced under-reliance) under distribution shift, this condition showed weaker improvements in RSR (\ie mitigating over-reliance). 
In contrast, other conditions with error information (\ie \error{}, \taskxaierror{}, and \errorxai{}) were more effective in mitigating over-reliance but were less effective in mitigating under-reliance. 
One potential explanation is that the combination of Task XAI and Error XAI renders both the AI prediction process and the correction process interpretable and seemingly credible, 
thereby acting as a `safe signal' that encourages users to adopt AI advice. 
From the perspective of bounded rationality~\cite{kaur2024interpretability,conlisk1996bounded}, users facing complex tasks and limited cognitive resources may satisfice by relying on explanations that appear sufficiently coherent and trustworthy. 
While this reduces under-reliance by lowering the cognitive effort needed to engage with the AI, it can simultaneously foster over-reliance, as users may stop scrutinizing the AI’s errors once the explanations themselves feel sufficiently convincing. 
By comparison, participants who received error information without full corrective explanations (\ie \error{} and \taskxaierror{}) or Error XAI alone (\errorxai{}) made decisions with only partial interpretability of the AI prediction or correction process while remaining aware of AI errors, which may nudge them to be more cautious in adopting AI advice. 
While this helps reduce their over-reliance on AI systems, it comes at the cost of sometimes failing to leverage the AI when it is reliable.
Together, these findings highlight a design trade-off: explanatory credibility can promote confidence in AI advice, whereas error-oriented signals encourage caution. Balancing these signals may be critical for supporting calibrated reliance in human–AI decision making.


\paratitle{Positioning in Existing Literature}. 
In our user study, we found that providing error information (\ie predicted residuals or Error XAI) along with Task XAI led to more appropriate reliance on the AI system than Task XAI alone. 
This is in line with the findings of prior literature on user interventions~\cite{Chiang-IUI-2022,he2023knowing}, which showed that presenting both the strengths and weaknesses of an AI system can foster more calibrated reliance.
At the same time, similar to interventions that can reflect on the risk of adopting AI advice (\eg cognitive forcing functions~\cite{buccinca2021trust} and debugging-oriented interventions~\cite{he2024err}), we observed a reduction in the perceived helpfulness of the AI system when error information was provided (cf. Figure~\ref{fig:helpfulness}). 
Our findings suggest that AI explanations may \revise{support users' estimates through task-specific error knowledge and correction guidance}, \revise{complementing prior human-centered XAI research on user understanding and task-relevant skills}~\cite{rong2023towards,buccinca2025contrastive,kim2023help,liang2025benefits}.
While information about AI errors helps calibrate reliance, our findings indicate that the combination of Task XAI and Error XAI was less effective in mitigating over-reliance.
This observation resonates with several strands of prior work.
First, explanations for AI systems can create an illusion of exploratory depth~\cite{chromik2021think}, and combining multiple explanations may amplify this effect, thereby increasing the risk of over-reliance~\cite{he2025conversational}. 
Second, the explanations provided for both the AI system and its errors make the AI system appear to be more credible and plausible. 
As pointed out by prior work~\cite{jin2024plausibility}, the perceived plausibility may bias users to trust the AI system. 
Meanwhile, due to limited cognitive resources and bounded rationality, participants may satisfice with seemingly plausible and coherent explanations, potentially triggering over-reliance~\cite{chen2023understanding,kaur2024interpretability}.



While most prior work implicitly assumes that AI systems are reliable decision assistants, this assumption often breaks down when they encounter out-of-distribution (OOD) data~\cite{Chiang-IUI-2022,liu2021understanding}. 
When both users and AI systems fall short on OOD data, the effectiveness of the human-AI team becomes severely limited. 
Error XAI helps alleviate this bottleneck by improving decision outcomes and supporting calibrated reliance (cf. Figure~\ref{fig:h2-pointplot}). 
Meanwhile, we also observed that Error XAI may help participants \revise{refine their estimates of ground truth using task-specific error knowledge and correction guidance} (cf. Figure~\ref{fig:h3-pointplot}).
To the best of our knowledge, this work represents one of the first efforts to provide user-facing correction support that helps users recognize AI limitations under distribution shifts and make informed adjustments to improve decision outcomes.


\subsection{Implications of Our Work}

\paratitle{Facilitating Appropriate Reliance with Complementary Explanations}. 
Our findings provide theoretical and design insights into how XAI can support appropriate reliance by combining complementary explanatory signals.
Participants achieved better task performance and reliance calibration when provided with error information, although exposing AI errors alone negatively affected perceptions of the AI system.
We observed that Task XAI alone slightly improved perceived helpfulness of the AI system, whereas error information reduced it.
However, when both Task XAI and Error XAI were presented together, participants rated each explanation as more helpful---particularly the Task XAI---than when either was provided alone. 
This suggests a complementary effect: transparency about system behavior (Task XAI) enhances perceived trustworthiness, while diagnostic error information signals honesty about system limitations.
Together, these explanation types support users in recognizing potentially flawed predictions while supporting calibrated use of AI advice. 
By combining transparency with diagnostic insight, complementary explanations provide a more balanced understanding of AI capabilities and limitations.
Our findings highlight an important design trade-off. When error information dominates, users may become overly cautious and exhibit under-reliance on AI. 
Conversely, explanations that appear comprehensive and credible may encourage over-reliance. 
Explanations, therefore, play a dual role in shaping the balance between confidence and caution. 
Future work should investigate explanation design strategies for maintaining this balance and minimizing unintended effects on reliance.




\paratitle{Future Directions for Error-Aware Decision Support and Evaluation}. 
Our work has important implications for developing effective XAI tools for AI-assisted decision making in out-of-distribution (OOD) scenarios. 
While prior work~\cite{liu2021understanding,Chiang-IUI-2022} has focused on helping users recognize the risks of relying on AI under distribution shifts, less attention has been paid to providing actionable guidance for correcting AI errors.
Our findings suggest that providing actionable correction guidance can help users address AI errors arising from distribution shifts, thereby strengthening decision support in OOD scenarios. 
By explaining AI prediction residuals, Error XAI not only helps identify regions of systematic prediction error 
but also provides interpretable and actionable guidance for refining AI predictions. 
Future work can explore XAI methods or complementary toolkits that offer actionable correction guidance while minimizing unintended skepticism caused by communicating system limitations. 
Beyond system design, our study contributes evaluation approaches for assessing reliance and appropriate reliance in regression-based decision tasks. 
We introduced measures such as R(-U,+AI) and R(-AI,+G) to capture reliance on the AI system and \revise{the relative distances of final estimates from ground truth and original AI predictions}, respectively. We also adapted RAIR and RSR to the regression setting.
These metrics provide tools for assessing calibrated reliance and human–AI collaboration in regression-based decision contexts with continuous AI predictions. 
While XAI methods can help users adjust their reliance on AI systems, inferring the `ground truth' remains more challenging. 
Future research could refine this study design and \revise{investigate whether repeated use of task-specific error knowledge and correction guidance supports longer-term learning and task-relevant skill development}.

\subsection{Caveats and Limitations}
\label{sec-discussion-limitations}
\paratitle{Generalization}. 
In this work, the proposed Error XAI is designed specifically for a regression setup on tabular datasets. 
Although the same residual-based idea can be adapted to other prediction settings, its implementation may require task-specific modifications. 
For example, in classification tasks, Error XAI could be adapted to predict residuals over logits or probability scores, but correction guidance across multiple classes may impose additional cognitive demands on users.
Similarly, the current combination of decision trees and sparse linear models may not be optimal for tasks with unstructured data, such as text, audio, or images. 
Future work could explore alternative residual modeling and explanation techniques that preserve interpretability while scaling Error XAI to more complex domains and modalities. 
\paratitle{Potential Bias}. 
To mitigate ordering effects and first-impression biases regarding AI competence~\cite{Tolmeijer-UMAP-2021}, task order was randomized. \revise{Describing the AI as a ``highly accurate and complex model'' in the tutorial may have raised expectations of AI competence and reduced confidence in participants' own estimates.} 
\revise{To ensure participants understood the task and the interfaces provided in their assigned condition, we used step-by-step tutorials and comprehension checks before the main tasks.}
\revise{Condition-specific comprehension checks may have retained more capable participants or imposed additional fatigue, and our post-screening data cannot rule out this potential confound. However, under distribution shift, mean accuracy was lower with Task XAI than with No XAI (19.6\% vs. 33.6\%), whereas it was higher with Task XAI + Error XAI than with Error XAI (54.1\% vs. 39.2\%). These opposing patterns do not support either a uniform capability advantage or a uniform fatigue-related impairment associated with additional screening. AI reliance likewise decreased in the former comparison but increased in the latter. Significant interactions between Task XAI and error information for accuracy and AI reliance further indicate that these patterns varied with the information provided. Appendix~\ref{sec-appendix-screenout} provides detailed screening information and supporting analyses. Together, these findings argue against a simple explanation of the observed benefits based on systematically more capable or more fatigued participants in conditions with additional screening.}



\paratitle{Limitations of Error XAI}. 
While our experimental results demonstrate the potential of Error XAI in promoting appropriate reliance on AI systems, this approach also has several limitations. 
First, Error XAI relies on a model tree composed of decision trees and sparse linear models. 
When residual patterns exceed the representational capacity of this structure, prediction accuracy and explanation quality may degrade. 
Second, Error XAI depends on the reliability of the predicted residuals. 
If the residual estimates are inaccurate or poorly calibrated, the resulting correction guidance may mislead users, encourage unnecessary adjustments, or reduce appropriate reliance. 
Third, the benefits of Error XAI are most pronounced in contexts where AI systems exhibit meaningful uncertainty or systematic errors. 
When an AI system already achieves near-complete coverage of a task or residual errors are negligible, the additional effort required to interpret correction guidance may offer limited added value. 
Future work should explore more expressive yet interpretable residual models, methods for calibrating and communicating uncertainty in residual estimates, and criteria for determining when correction guidance is beneficial enough to be shown to users.

\paratitle{Practical Implications and Responsible Use}. The practical value of Error XAI depends on whether users can appropriately interpret and act on error information. 
Residual-based correction guidance may be most useful for trained decision makers who have sufficient task knowledge to critically evaluate both the AI prediction and the suggested correction, rather than for users who are expected to follow error signals directly. 
Moreover, Error XAI should not be treated as a substitute for model monitoring, auditing, or retraining. 
Because Error XAI is itself an AI-based component that predicts when and how another AI system may be wrong, it can also be inaccurate or miscalibrated. 
When its residual estimates are wrong, the resulting correction guidance may be misleading, particularly when combined with other plausible explanations that make the overall system appear more credible and discourage further scrutiny.
Responsible deployment should therefore treat Error XAI as decision support rather than authority, and validate its behavior across domains, user groups, and distribution-shift scenarios before real-world use.
\section{Conclusion}
This work introduces Error XAI, a method that predicts potential AI errors in the form of residuals, providing users with interpretable and actionable AI error information.
Rather than explaining predictions alone, Error XAI highlights where and how AI systems are likely to deviate from ground truth, offering interpretable signals that support error recognition and correction. 
Using lightweight interpretable models, Error XAI provides localized correction guidance without requiring retraining of the underlying AI system.
Through a validation study across three regression tasks, we showed that Error XAI can capture residual errors associated with distribution shifts.
In a controlled user study, we found that providing error information about an AI system can help calibrate user reliance on the AI system (\textbf{RQ1}).
Furthermore, we observed that participants with access to AI prediction residuals \revise{formed final estimates closer to ground truth relative to the original AI predictions under distribution shifts} (\textbf{RQ2}).
We also found that combining explanations of system behavior and system errors can shift reliance in different ways: explanations that appear sufficiently plausible and coherent may encourage over-reliance, 
whereas emphasizing error information alone may induce under-reliance.
These findings highlight the need to balance explanatory signals to align perceived plausibility with actual system capability.


Taken together, our findings suggest that explaining AI limitations is as important as explaining AI capabilities. 
By foregrounding errors associated with distribution shifts, Error XAI provides a user-facing correction support for AI-assisted decision making under distribution shifts, 
helping users recognize potential model failures, adjust flawed AI predictions, and calibrate their reliance during deployment.
We hope this work encourages future XAI research to move beyond increasing transparency toward designs that explicitly support error awareness, correction, and calibrated reliance in human–AI decision making.


\begin{acks}
Generative AI tools were used to assist with language polishing. This research is supported by the Ministry of Education, Singapore (Award No: T1 251RES2619), the National Research Foundation, Singapore and Infocomm Media Development Authority under its Trust Tech Funding Initiative (Award No: DTC-RGC-09). Any opinions, findings and conclusions or recommendations expressed in this material are those of the author(s) and do not reflect the views of National Research Foundation, Singapore and Infocomm Media Development Authority.
\end{acks}

\bibliographystyle{ACM-Reference-Format}
\bibliography{error_xai}

\clearpage
\appendix

\section{Appendix}

\subsection{Screenout Analysis}
\label{sec-appendix-screenout}

\revise{All conditions included a basic task check (Figure~\ref{fig:screening-task}). The Task XAI and Error XAI interface checks are shown in Figures~\ref{fig:screening-explainer} and~\ref{fig:screening-correction}, respectively. Table~\ref{tab:screening-by-condition} summarizes the checks by condition, the number screened out, and the final analyzed sample. Each check followed its corresponding tutorial, and an incorrect answer ended participation without an opportunity to retry. The \error{} condition provided a numerical correction without an additional explanation-interface check. Tutorials and checks were tailored to avoid exposing participants to tools absent from their condition.}

\par\medskip
\noindent\begin{minipage}{\linewidth}
    \centering
    \captionof{table}{\revise{Screening design and participant counts. B: basic task check; T: Task XAI check; E: Error XAI check. Screen-outs are totals for each condition; retained counts refer to the sample size retained for analysis.}}
    \label{tab:screening-by-condition}
    \small
    \setlength{\tabcolsep}{4pt}
    \renewcommand{\arraystretch}{1.18}
    \revise{%
    \begin{tabular}{@{}p{.44\linewidth}p{.20\linewidth}rr@{}}
        \toprule
        Condition & \shortstack[l]{Planned\\checks} & \shortstack{Screened\\out} & Retained \\
        \midrule
        \control{}      & B         & 13 & 25 \\
        \error{}        & B         & 13 & 27 \\
        \errorxai{}     & B + E     & 3 & 26 \\
        \taskxai{}      & B + T     & 25 & 26 \\
        \taskxaierror{} & B + T     & 36 & 27 \\
        \errorxaiplus{} & B + T + E & 22 & 27 \\
        \midrule
        Total & & 112 & 158 \\
        \bottomrule
    \end{tabular}}
\end{minipage}
\par\medskip


\paratitle{\revise{Screening and Between-Condition Comparisons}}.
\revise{Condition-specific checks may have retained more capable participants or imposed additional fatigue. The available post-screening results cannot isolate screening from the effects of the interfaces, but they allow us to examine whether the observed differences follow either of these explanations consistently.}

\revise{First, screening requirements did not differ between \control{} and \error{}: both used only the basic task check and each had 13 screen-outs. Under distribution shift, mean accuracy was 33.6\% in \control{} and 50.4\% in \error{}, while mean absolute error (MAE) was 65.6k and 39.0k, respectively (Figures~\ref{fig:h2-pointplot}(a) and~\ref{fig:mae-pointplot}(b)). These descriptive differences occurred under the same screening requirements and exclusion counts.}

\revise{Second, the additional screening in Task XAI conditions was not accompanied by a uniform performance advantage or disadvantage. Under distribution shift, Task XAI had no significant main effect on accuracy ($p=.9954$), MAE ($p=.5792$), RSR ($p=.1834$), or AI reliance ($p=.3298$; Table~\ref{tab:art-res}). Mean accuracy was lower in \taskxai{} than in \control{} (19.6\% versus 33.6\%), whereas it was higher in \errorxaiplus{} than in \errorxai{} (54.1\% versus 39.2\%; Figure~\ref{fig:h2-pointplot}(a)). This opposing pattern does not support a uniform capability advantage or fatigue-related impairment associated with the additional screening.}

\revise{The reliance results likewise varied by the error information provided. Mean $R(-U,+AI)$ decreased from 0.464 in \control{} to 0.355 in \taskxai{}, but increased from 0.324 in \errorxai{} to 0.627 in \errorxaiplus{} (Figure~\ref{fig:h1-pointplot}(b1)). The significant interactions between Task XAI and error information for accuracy ($p=.0003$), MAE ($p=.0022$), and AI reliance ($p=.0049$) further show that these differences depended on the combination of information provided (Table~\ref{tab:art-res}).}

\revise{Taken together, these patterns argue against a simple explanation of our findings based on systematically more capable or more fatigued participants in conditions with additional screening. The reported main effects of error information on accuracy, MAE, and $R(-AI,+G)$ were significant (all $p<.0001$; Table~\ref{tab:art-res}).} 

\subsection{Additional Study Details and Analyses}
\label{sec-appendix-additional}
\paratitle{Study Variables}. Table~\ref{tab:variables} presents an overview of all the variables considered in our study. Based on reliance patterns summarized in Table~\ref{tab:reliance_patterns_AI}, these measures can be calculated as:
$$\textnormal{\textbf{RAIR}} = \frac{\textnormal{Positive AI reliance}}{\textnormal{Positive AI reliance + Negative self-reliance}},$$
$$\textnormal{\textbf{RSR}} = \frac{\textnormal{Positive self-reliance}}{\textnormal{Positive self-reliance + Negative AI reliance}}.$$

\begin{table}[htbp]
	\centering
	\caption{Reliance patterns considered in~\cite{schemmer2022should}. $y^{(0)}$ is the initial user decision, and $y^{(1)}$ is the user decision after the AI advice.}
	\label{tab:reliance_patterns_AI}
	\begin{tabular}{c | c | c | c }
	    \hline
        $y^{(0)}$ & \textbf{AI advice}&  $y^{(1)}$ & \textbf{AI Reliance}\\
        \hline
        \hline
        Inaccurate& Accurate& Accurate& Positive AI reliance\\
        Inaccurate& Accurate& Inaccurate& Negative self-reliance\\
        Accurate& Inaccurate& Accurate& Positive self-reliance\\
        Accurate& Inaccurate& Inaccurate& Negative AI reliance\\
    \hline
	\end{tabular}
\end{table}

\begin{table*}[htbp]
	\centering
	\caption{The different variables considered in our experimental study. ``DV'' refers to the dependent variable. \textbf{RAIR}, \textbf{RSR}, \textbf{R(-AI,+G)} are indicators of appropriate reliance.}
	\label{tab:variables}
	\begin{small}
    \scalebox{.92}{
	\begin{tabular}{c | c | c | c}
	    \hline
	    \textbf{Variable Type}&	\textbf{Variable Name}& \textbf{Value Type}& \textbf{Value Scale}\\
	    \hline \hline

	    \hline
	    \multirow{2}{*}{Performance}& Accuracy& Continuous, Interval& [0.0, 1.0]\\
            & Mean Absolute Error (MAE)& Continuous& [0, 1,000 k]\\
	    \hline
	    \multirow{2}{*}{Reliance (DV)}& R(-U,+AI)& Continuous& [-1.0, 1.0]\\
        & R(-U,+AI*)& Continuous& [-1.0, 1.0]\\
        \hline
	    \multirow{3}{*}{Appropriate Reliance (DV)}& RAIR & Continuous& [0.0, 1.0]\\
	    & RSR& Continuous& [0.0, 1.0]\\
            & R(-AI,+G)& Continuous& [-1.0, 1.0]\\
     \hline
     \multirow{3}{*}{Covariates}& Task Experience& Categorical& 1: No experience, 4: Extensive experience \\
     & AI Experience& Categorical & 1: No experience, 4: Extensive experience \\
     & AI Interest& Categorical& 1: No interest, 4: Extensive interest \\
     \hline
	    \multirow{2}{*}{Other}& Perceived Helpfulness& Likert& -3: Strongly Disagree, 3: Strongly Agree \\
        & Reason for Helpfulness& Text& Open Text \\
	    \hline
	\end{tabular}
    }
	\end{small}
\end{table*}

\begin{figure*}[htbp]
    \centering
    \includegraphics[width=.85\textwidth]{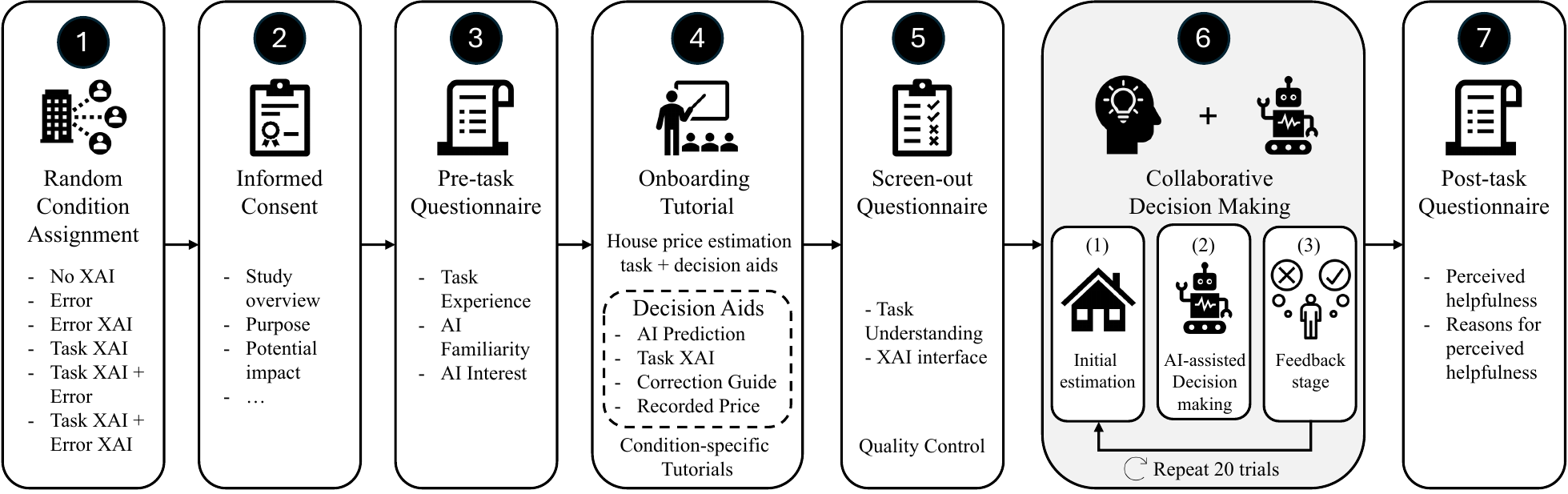}
    \caption{Overview of the study procedure.}
    \label{fig:procedure}
    \Description{This figure aligns with our description of procedure. We start with condition assignment, informed consent, and pre-task questionnaires. After that, users receive step-by-step onboarding tutorials and can proceed only after answering all screen-out questionnaires correctly. Later, they will be asked to complete 20 house price estimation tasks (with randomized order). After task completion, they will answer post-task questionnaires to indicate perceived helpfulness of provided decision aids and rationales for the perceived helpfulness.}
\end{figure*}

\paratitle{Participant Feedback}.
\revise{In the post-task questionnaire, participants provided open-text explanations for their helpfulness ratings. Table~\ref{tab:helpful-reasons} summarizes the themes and frequencies of positive and negative feedback for each component.}

\begin{table*}[htbp]
\centering
\caption{Participants' reasons for \revise{finding each component helpful or unhelpful}, grouped by common themes. \revise{Fractions indicate theme counts out of the positive or negative responses for each component.}}
\label{tab:helpful-reasons}
\scalebox{0.85}{
\begin{tabular}{m{2.3cm}p{6.5cm}p{5.5cm}}
\hline
\textbf{Component} & \textbf{Reasons for being helpful} & \textbf{Reasons for not being helpful} \\
\hline
\multirow{7}{*}{\begin{tabular}[c]{@{}l@{}}\textbf{AI System}\end{tabular}}& 
\begin{itemize}[leftmargin=*, nosep]
    \item It provides a good baseline. (46/138)
    \item It is accurate/close to the recorded price. (38/138)
    \item It provides adjustment/refinement on my estimation. (27/138)
    \item It provides transparency/rules/insights. (14/138)
\end{itemize} &
\begin{itemize}[leftmargin=*, nosep]
    \item Inconsistent with recorded prices (5/10)
    \item Lacked transparency and was difficult to interpret (3/10)
    \item not helpful without a correction guide (1/10)
    \item Inconsistent with AI explainer (1/10)
\end{itemize} \\
\hline
\multirow{7}{*}{\begin{tabular}[c]{@{}l@{}}\textbf{Task XAI}\end{tabular}}& 
\begin{itemize}[leftmargin=*, nosep]
    \item Clarity with breakdown of partial prices, improved understanding of feature contribution. (34/63)
    \item It provides clarity and simplicity. (14/63)
    \item It provides adjustment/refinement on their own estimation. (8/63)
\end{itemize}&
\begin{itemize}[leftmargin=*, nosep]
    \item Not consistent with AI system (4/8)
    \item Not consistent with recorded price (1/8)
    \item Reported as unreliable (1/8)
    \item Not understand its purpose (1/8)
    \item Worse version of AI system (1/8)
\end{itemize} \\
\hline
\multirow{7}{*}{\shortstack{\textbf{Correction}\\\textbf{Guide}}} & 
\begin{itemize}[leftmargin=*, nosep]
    \item It provides actionable adjustments to AI system/my estimations. (43/92)
    \item It provides transparency and feature understanding. (20/92)
    \item It makes the AI estimation more precise. (10/92)
\end{itemize}&
\begin{itemize}[leftmargin=*, nosep]
    \item Not easy to understand; explanation felt arbitrary (2/5)
    \item Original AI system was more precise (1/5)
    \item Lacked veracity and was confusing (1/5)
    \item No explanation for correction (1/5)
\end{itemize} \\
\hline
\end{tabular}
}
\end{table*}

\paratitle{Correlation Analysis}. To analyze the impact of user factors (\ie task experience, AI experience, and AI interest collected in pre-task questionnaires), we conducted Spearman
rank-order tests between these variables and all dependent variables. No significant correlations are found. 
We further examined the correlations between dependent variables and perceived helpfulness of the AI system, Task XAI, and the correction guide. Perceived helpfulness of the AI system was positively correlated with reliance on AI advice ($r=.219$, $p=.006$). Perceived helpfulness of Task XAI was moderately correlated with $R(-AI,+G)$ ($r=.389$, $p<.001$) and weakly correlated with RSR ($r=.260$, $p=.020$), suggesting that participants who found Task XAI helpful were more likely to produce estimates closer to the ground truth and exhibit reduced over-reliance. Perceived helpfulness of error information was positively correlated with reliance on corrected AI advice ($R(-U,+AI^*)$, $r=.209$, $p=.031$).

\subsection{User Interfaces}

\begin{figure*}[htbp]
    \centering
    \includegraphics[width=0.9\textwidth]{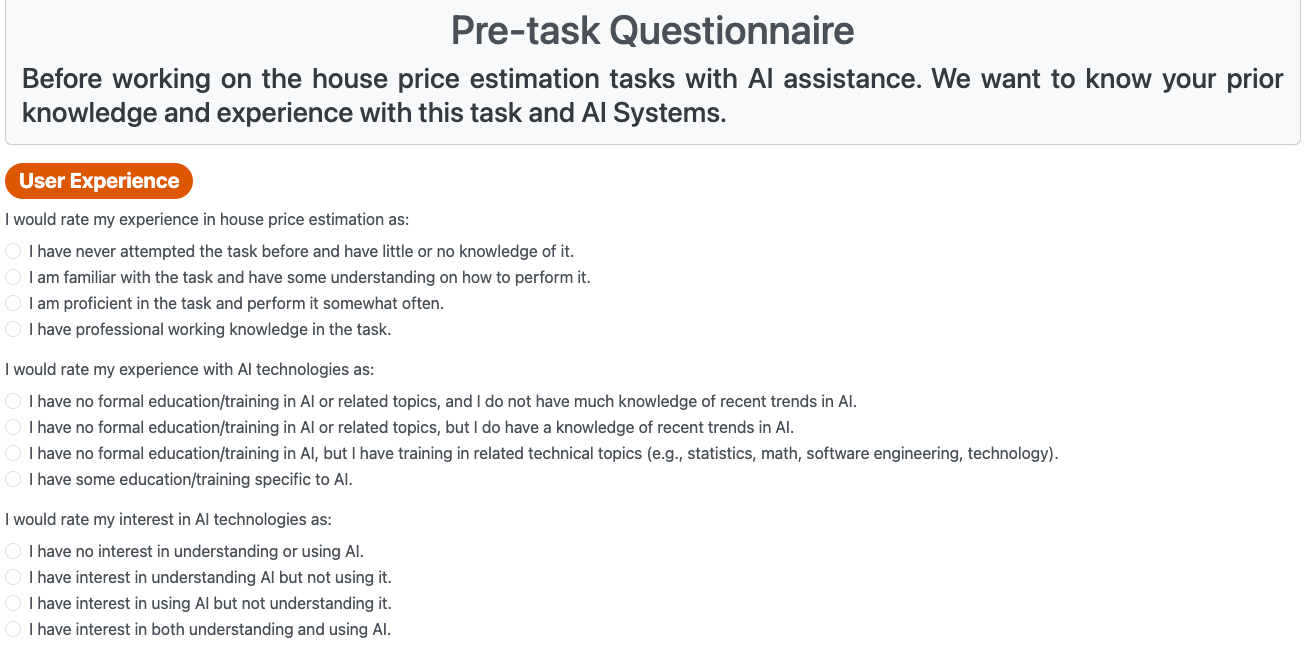}
    \caption{Questions on users’ prior experience with housing price estimation and AI background.}
    \label{fig:questionnaire-experience}
    \Description{The pre-task questionnaire contains three single-choice questions, each with four options. They assess experience estimating house prices, AI background, and interest in AI. The options distinguish task experience from no prior experience to professional knowledge, AI familiarity from formal AI or related technical training, and interest in understanding AI from interest in using it.}
\end{figure*}

\begin{figure*}[htbp]
    \centering
    \includegraphics[width=0.9\textwidth]{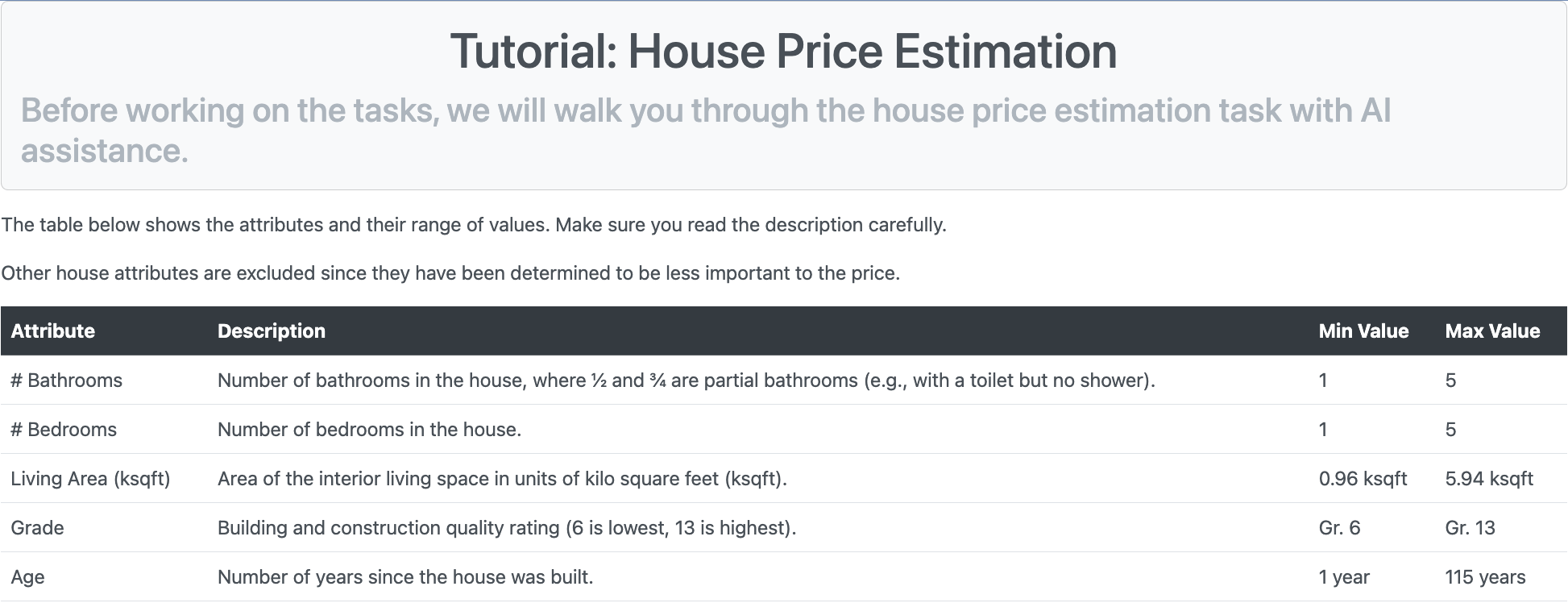}
    \caption{Tutorial on the attributes for the house price estimation task.}
    \label{fig:task-tutorial}
    \Description{A table defines five house attributes and their ranges: bathrooms and bedrooms, each from 1 to 5; living area, from 0.96 to 5.94 thousand square feet; construction grade, from 6 to 13; and age, from 1 to 115 years. It explains partial bathrooms, living-area units, construction quality, and age as the years since the house was built.}
\end{figure*}

\begin{figure*}[htbp]
    \centering
    \includegraphics[width=0.9\textwidth]{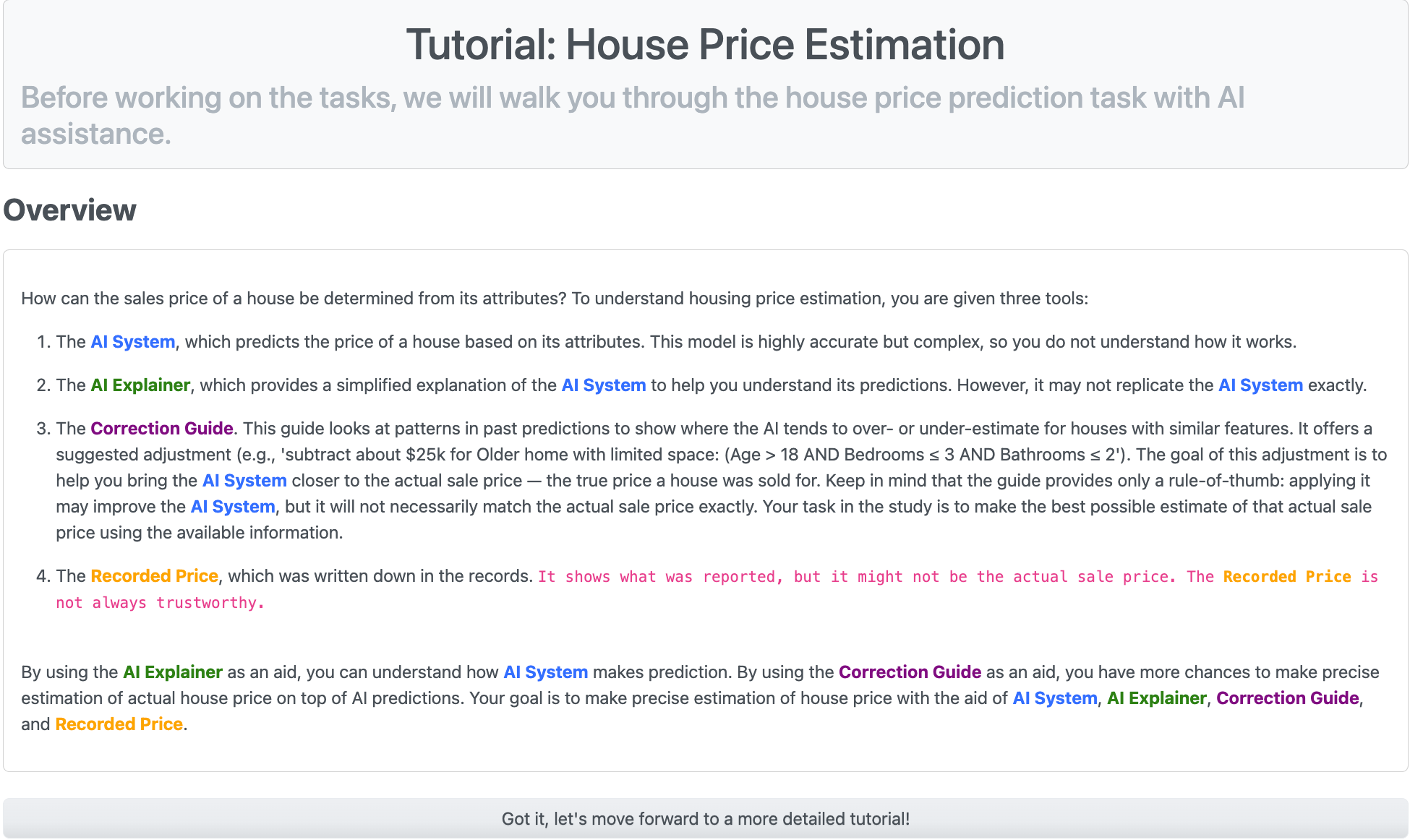}
    \caption{Introduction of different sources of house price estimation references.}
    \label{fig:info-tutorial}
    \Description{The tutorial introduces the AI System, AI Explainer, Correction Guide, and Recorded Price. It describes the AI System as highly accurate but complex, the AI Explainer as a simplified approximation of its predictions, and the Correction Guide as suggesting adjustments based on past error patterns. It states that corrections may not exactly match the actual sale price and warns that the Recorded Price is not always trustworthy.}
\end{figure*}

\begin{figure*}[htbp]
    \centering
    \includegraphics[width=0.9\textwidth]{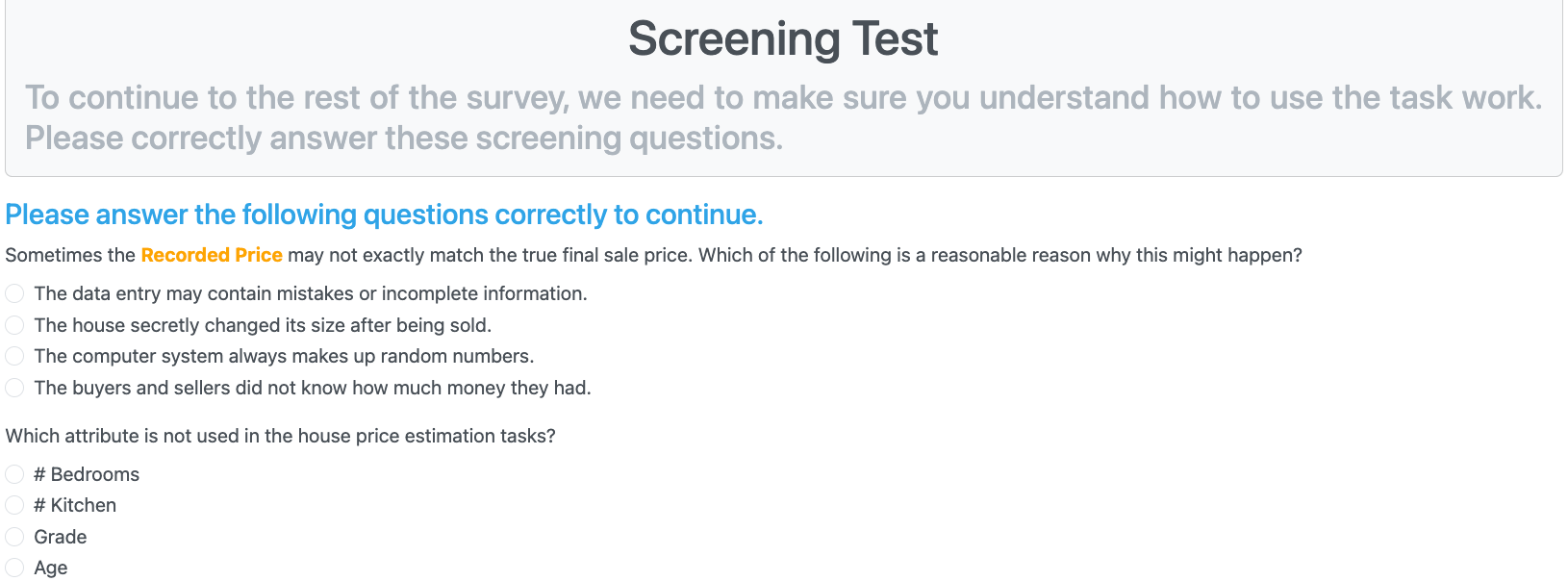}
    \caption{Screening questions for the house estimation task to check users’ comprehension.}
    \label{fig:screening-task}
    \Description{The basic screening page contains two multiple-choice questions, each with four options. The first asks why the Recorded Price may differ from the true final sale price, with data-entry mistakes or incomplete information among the options. The second asks which attribute is not used in the task, offering bedrooms, kitchen, grade, and age.}
\end{figure*}

\begin{figure*}[htbp]
    \centering
    \includegraphics[width=0.9\textwidth]{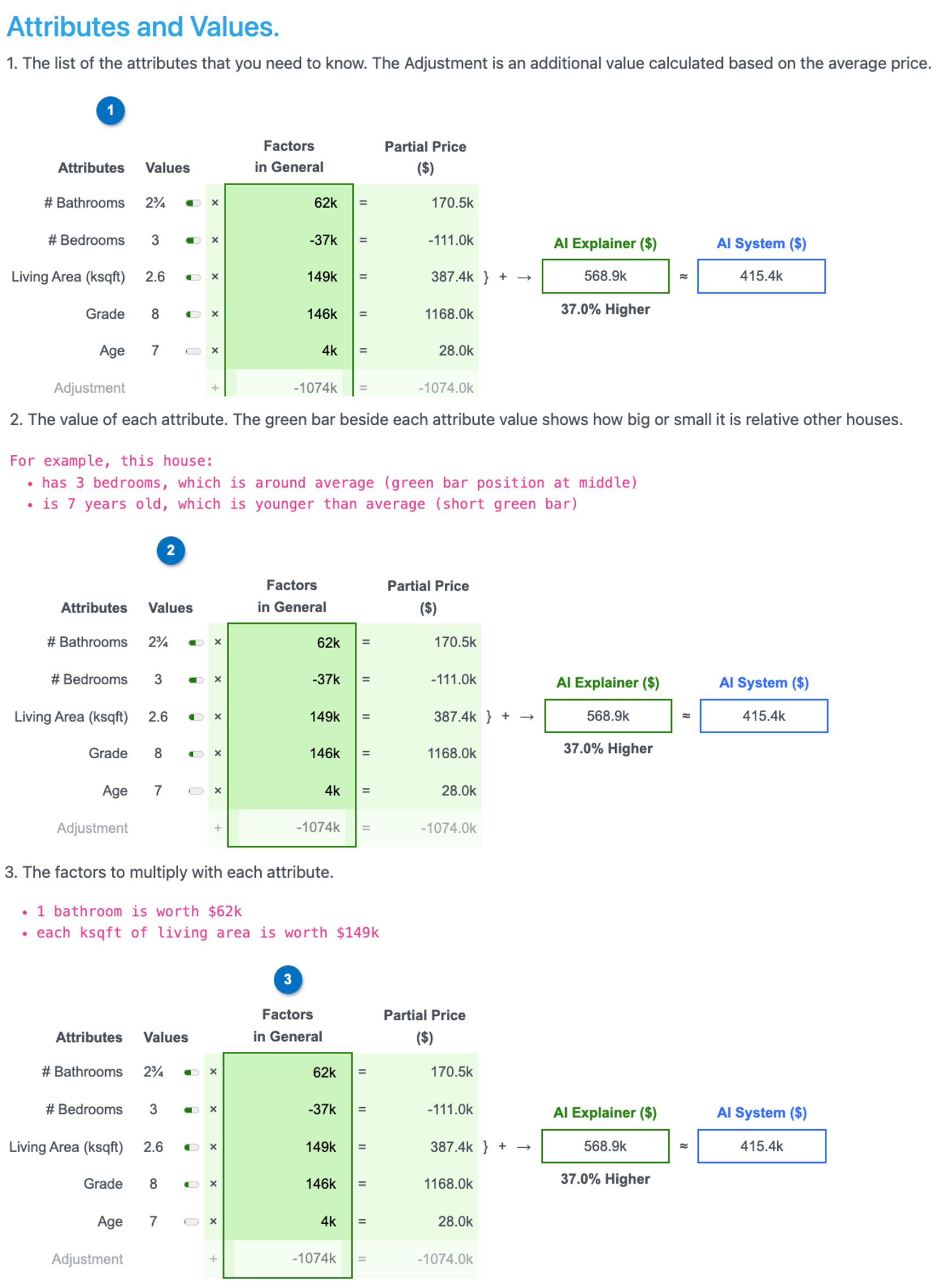}
    \caption{Tutorial on the attributes, values, and factors of the Task XAI interface.}
    \label{fig:explainer-tutorial-1}
    \Description{Three numbered tutorial steps identify the house attributes, their values, and the factors used by the AI Explainer. Green bars beside attribute values indicate their relative size compared with other houses. The example describes three bedrooms as around average and a seven-year-old house as younger than average. The factor column gives the coefficient multiplied by each attribute value to obtain its partial price.}
\end{figure*}

\begin{figure*}[htbp]
    \centering
    \includegraphics[width=0.8\textwidth]{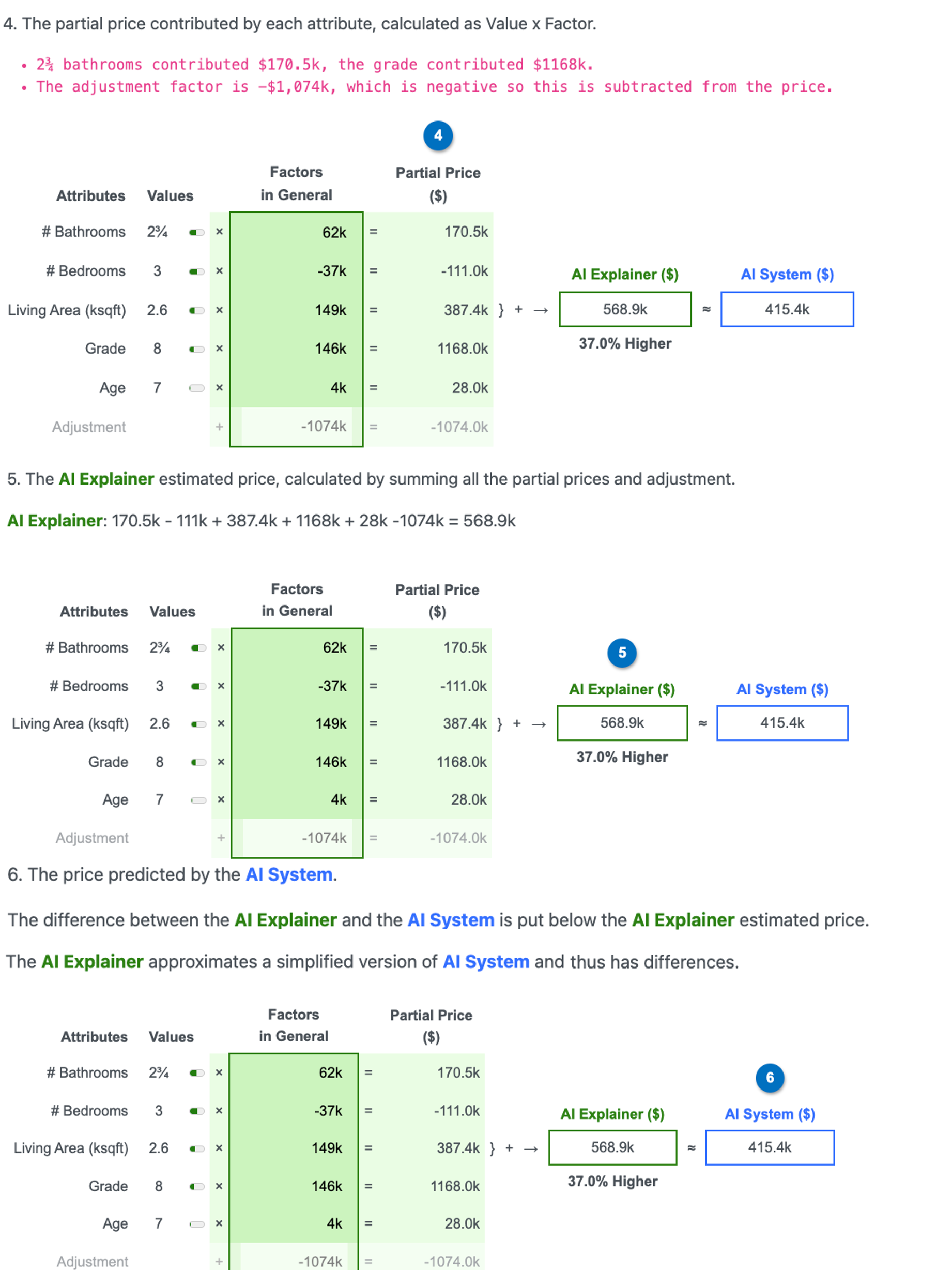}
    \caption{Tutorial on the partial prices and calculation of AI Explainer by adding the partial prices to simulate the AI system in the Task XAI interface.}
    \label{fig:explainer-tutorial-2}
    \Description{Tutorial steps explain that each partial price is the attribute value multiplied by its factor, and that the partial prices and adjustment are summed to obtain the AI Explainer's estimate. In this example, the estimate is 568.9k dollars, compared with the AI System's 415.4k dollars; the interface labels it 37 percent higher. The tutorial notes that the simplified explainer does not exactly reproduce the AI System.}
\end{figure*}

\begin{figure*}[htbp]
    \centering
    \includegraphics[width=0.9\textwidth]{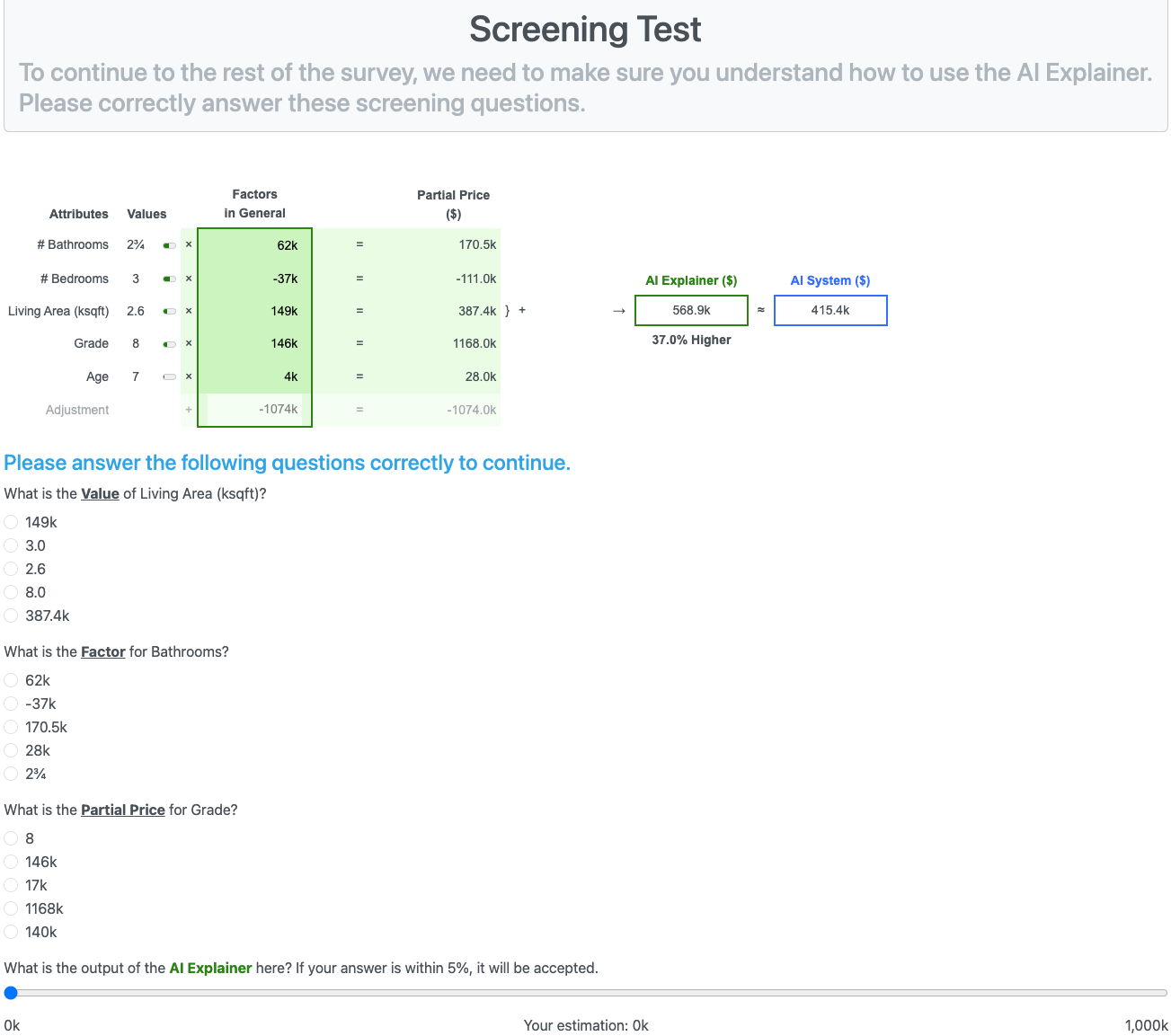}
    \caption{Screening questions for Task XAI to check users’ comprehension.}
    \label{fig:screening-explainer}
    \Description{The Task XAI screening page shows an AI Explainer example followed by four questions. Three multiple-choice questions ask for the living-area value, the bathroom factor, and the partial price for grade. The displayed values are 2.6, 62k, and 1168k, respectively. The final question uses a slider to report the AI Explainer's output, shown as 568.9k dollars; the prompt states that answers within 5 percent are accepted.}
\end{figure*}

\begin{figure*}[htbp]
    \centering
    \includegraphics[width=0.8\textwidth]{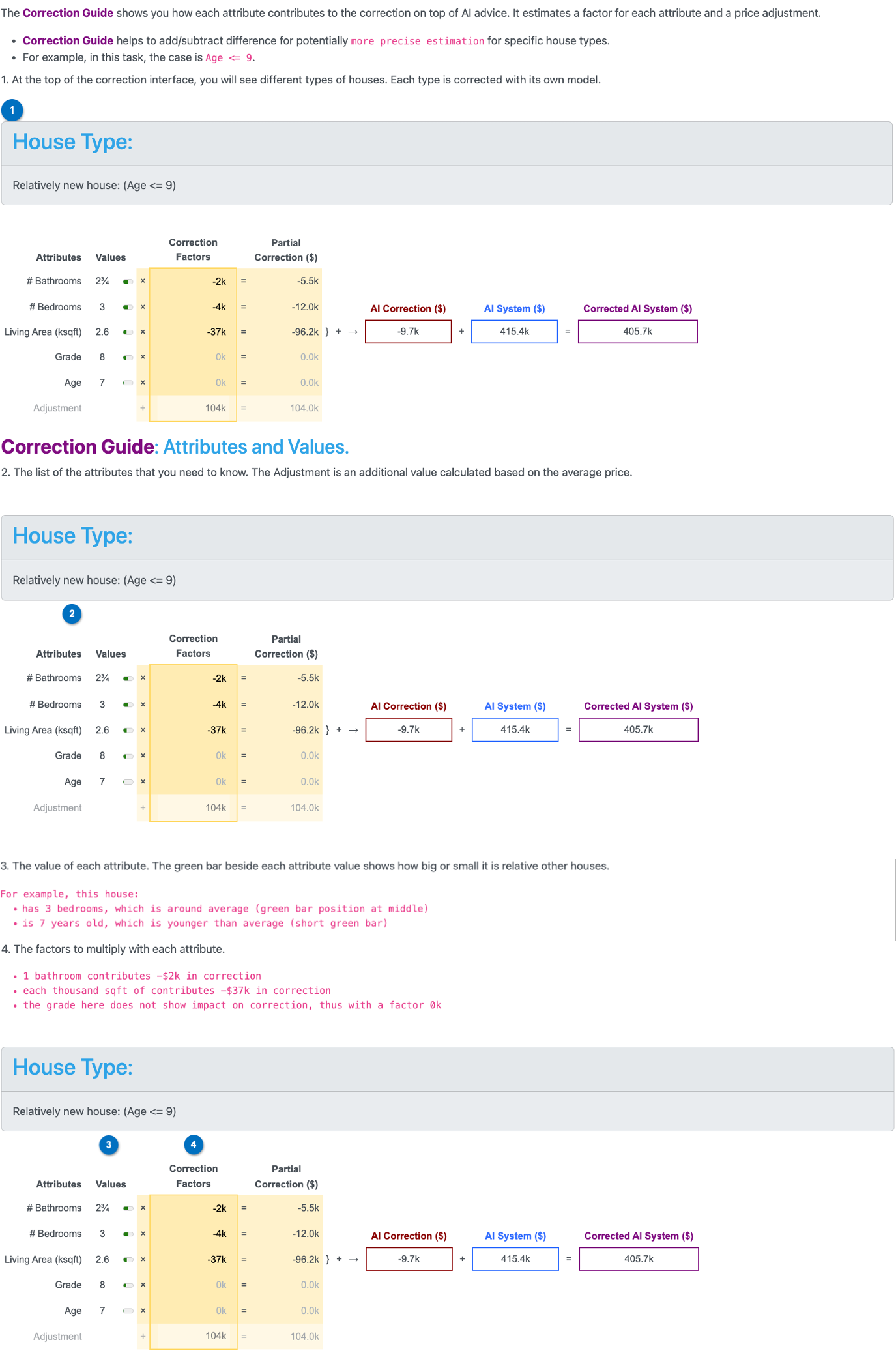}
    \caption{Tutorial on the house type (\ie detected error regions), attributes, and correction factors of the Correction Guide interface.}
    \label{fig:correction-tutorial-1}
    \Description{Numbered tutorial steps identify the house-type rule, attributes, values, and correction factors. The displayed house type is relatively new, defined by age at most nine years. Green bars compare attribute values with those of other houses. The example shows negative correction factors for bathrooms, bedrooms, and living area, and zero factors for grade and age. Each house type uses its own correction model.}
\end{figure*}

\begin{figure*}[htbp]
    \centering
    \includegraphics[width=0.9\textwidth]{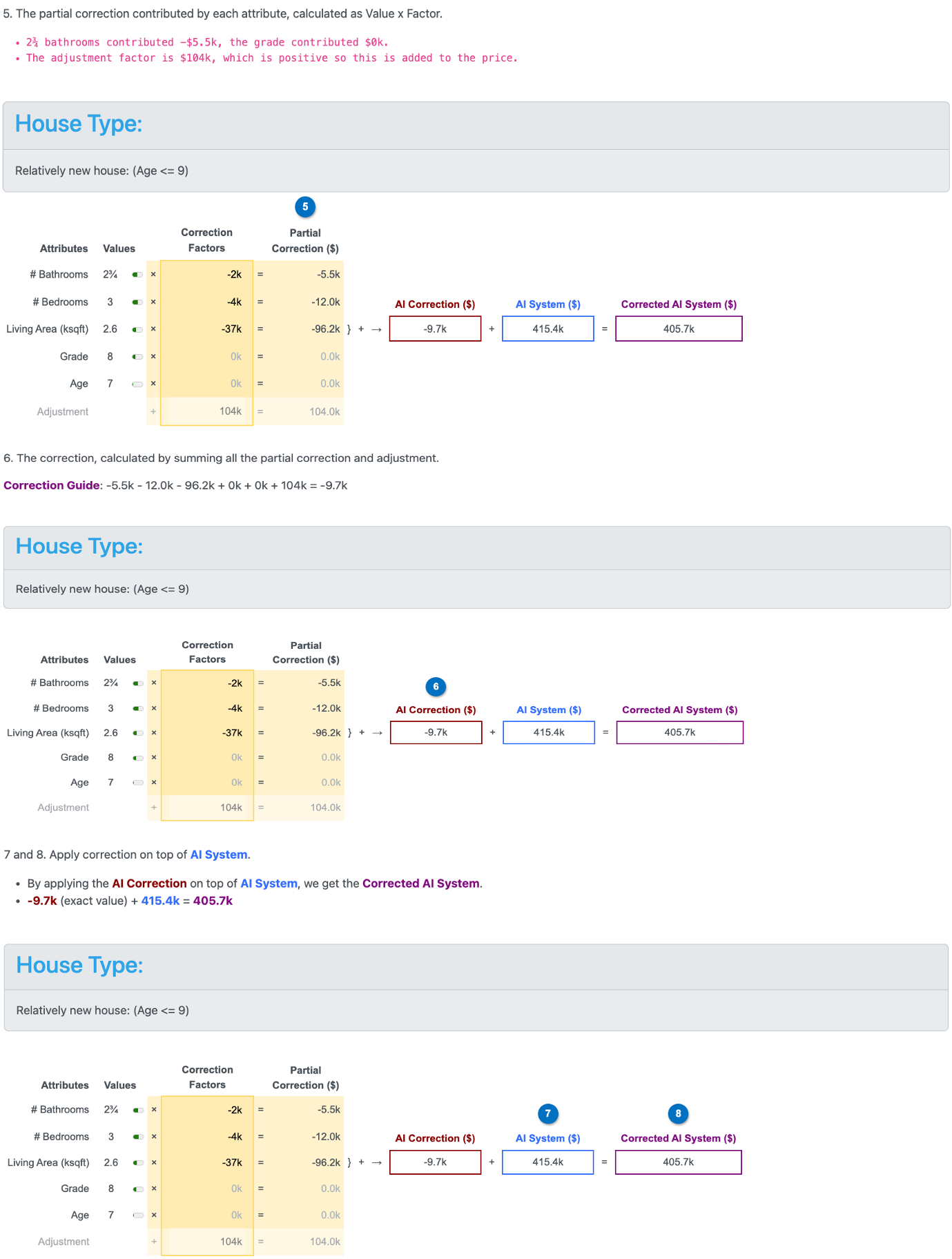}
    \caption{Tutorial on the partial correction and calculation of the AI correction (\ie AI prediction residuals) by adding the partial corrections to fix the AI errors in the Correction Guide interface.}
    \label{fig:correction-tutorial-2}
    \Description{Worked steps multiply attribute values by correction factors to obtain partial corrections, sum these with the adjustment, and add the resulting correction to the AI prediction. In this example, the partial corrections and adjustment sum to -9.7k dollars. Adding this to the AI System's prediction of 415.4k dollars gives a Corrected AI System prediction of 405.7k dollars.}
\end{figure*}

\begin{figure*}[htbp]
    \centering
    \includegraphics[width=0.9\textwidth]{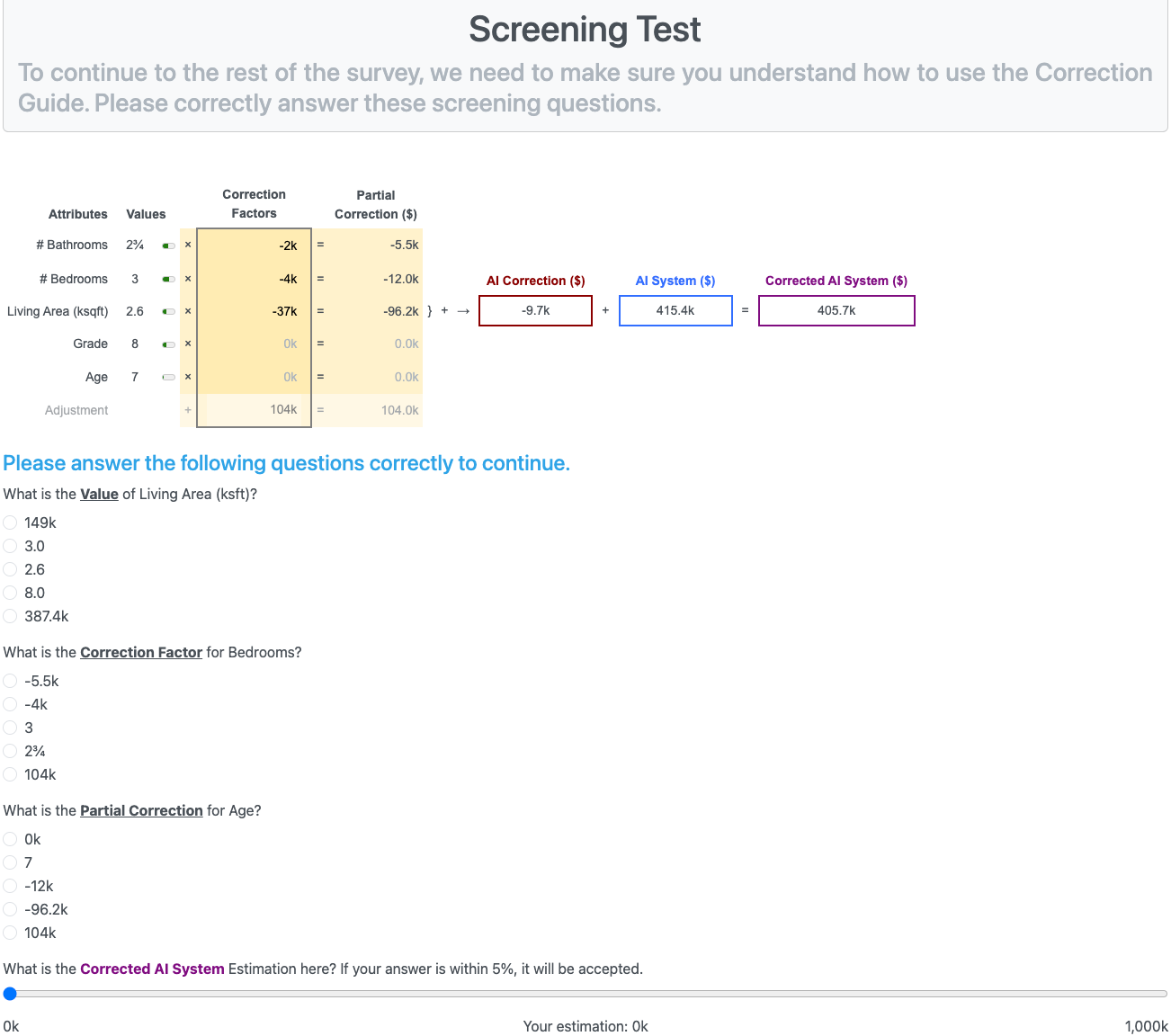}
    \caption{Screening questions for the correction guide to check users’ comprehension.}
    \label{fig:screening-correction}
    \Description{The Correction Guide screening page shows an example followed by four questions. Three multiple-choice questions ask for the living-area value, the correction factor for bedrooms, and the partial correction for age. The displayed values are 2.6, -4k, and 0k, respectively. The final question uses a slider to report the Corrected AI System's estimate, shown as 405.7k dollars; the prompt states that answers within 5 percent are accepted.}
\end{figure*}

\begin{figure*}[htbp]
    \centering
    \includegraphics[width=0.9\textwidth]{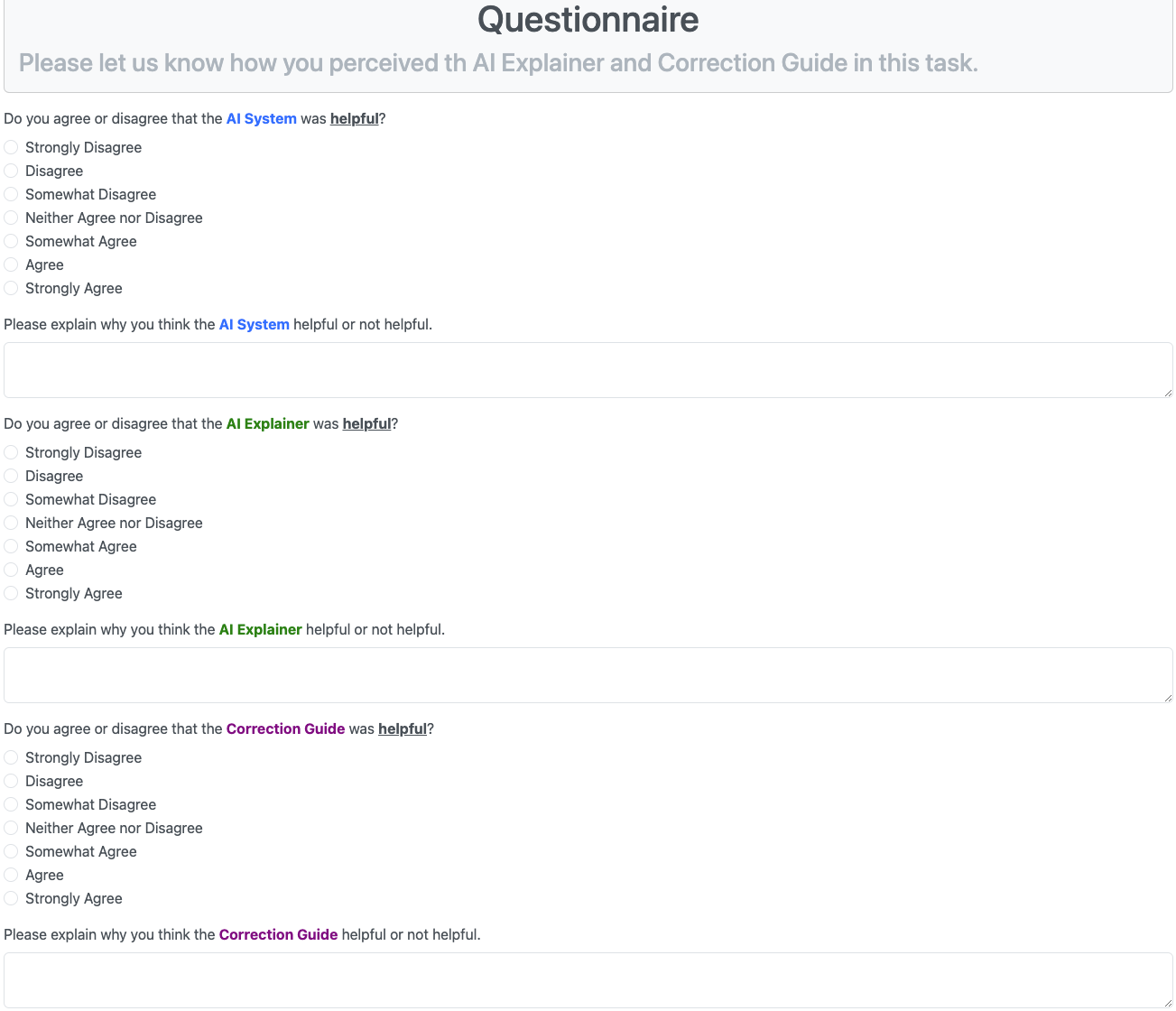}
    \caption{Questions on perceived helpfulness of AI System, AI explainer, and correction guide. We also collected text feedback to understand the reasons for perceived helpfulness.}
    \label{fig:questionnaire-helpfulness}
    \Description{The post-task questionnaire asks separately whether the AI System, AI Explainer, and Correction Guide were helpful. Each item uses seven agreement options, from Strongly Disagree to Strongly Agree, with Neither Agree nor Disagree at the midpoint. An open-text box after each rating asks why the participant found that component helpful or unhelpful.}
\end{figure*}

Figure~\ref{fig:questionnaire-experience} shows the pre-task questionnaire used to assess user task experience, AI experience, and AI interest. 
Figure~\ref{fig:task-tutorial}-\ref{fig:screening-correction} depicts the tutorials and screening questions we used in our study. Figure~\ref{fig:questionnaire-helpfulness} shows the post-task questionnaires used to collect perceived helpfulness and reasons for the perceived helpfulness.

\end{document}